\documentclass[11pt]{article}

\usepackage[a4paper,margin=1in]{geometry}
\usepackage{amsmath,amssymb,amsthm,mathtools}
\usepackage{enumitem,booktabs,array}
\usepackage[nopatch=footnote]{microtype}
\usepackage[hidelinks]{hyperref}
\hypersetup{pdftitle={The Price of Online Resilience in Resource Acquisition}}
\hypersetup{pdfauthor={Kumar Saurav}}

\newtheorem{definition}{Definition}
\newtheorem{theorem}{Theorem}
\newtheorem{proposition}[theorem]{Proposition}
\newtheorem{lemma}[theorem]{Lemma}
\newtheorem{corollary}[theorem]{Corollary}
\newcommand{\J}{\mathcal{J}}
\newcommand{\R}{\mathcal{R}}

\newcommand{\ALG}{\mathrm{ALG}}
\newcommand{\res}{\operatorname{res}}
\newcommand{\rank}{\operatorname{rank}}
\newcommand{\ind}{\mathbf{1}}

\title{The Price of Online Resilience in Resource Acquisition}
\author{Kumar Saurav \\ Shiv Nadar Institution of Eminence, Delhi-NCR (India) \\ kumar.saurav@snu.edu.in} 
\date{}
\begin{document}
\maketitle

\begin{abstract}
We study irrevocable online acquisition of resources for simultaneous task assignment. Each resource can perform at most one task at a time from its own set of eligible tasks. Resilience is the largest number of arbitrary resource failures after which all tasks can still be assigned. Under adversarial arrivals and unit costs, the planner must increase resilience by $\Delta$ whenever feasible. If each arriving resource qualifies for at most $d$ tasks, we determine the optimal worst-case ratio of expected spending to the offline minimum. With a specialist-only promise ($d=1$), the ratio is one. For $d\ge2$ and $H=\lfloor\log_2\Delta\rfloor$, it is exactly $d(1+H/2+(\Delta-2^H)/2^{H+1})$. A deterministic polynomial-time algorithm attains this ratio without knowing the horizon. The lower bound holds even for randomized policies that know the horizon and must succeed almost surely. We extend the result to intersecting-supermodular covering demands with arriving monotone submodular contributions under a bound on their total singleton values. We also characterize universal online optimality for a fixed initial pool and target through supermodularity of the deficit envelope. Finally, we study maximizing resilience gain under a strict budget of $1\le b\le T$ purchases from $T$ unit-cost offers. With unrestricted task counts and qualifications, the optimal competitive ratio is $\binom{T-1}{b-1}$ under adversarial order. Under uniform random order the corresponding supremum is $\frac{1}{b}\binom{T}{b-1}$.

\end{abstract}
\section{Introduction}\label{sec:intro}
Consider a shift with two jobs and one specialist assigned to each. A third employee qualified for either job suffices to cover any single absence. Hiring a second specialist for just one job leaves the other job exposed. Yet if a specialist for the other job arrives later, the two hires together achieve the same protection as the flexible employee. Should a manager commit to the first specialist before learning who else will apply?

The answer depends on the performance guarantee. Suppose two applicants will arrive and the first is a specialist for the first job. If the second specializes in the other job, a manager who must cover any single absence whenever possible has to hire both. If the second can perform either job, the same first decision forces two hires where advance information would have allowed one. With a strict budget of one hire, the manager can instead wait for a candidate who immediately improves resilience. These two policies illustrate how the objective changes the value of information.

We study this choice for a fixed set of simultaneous tasks and an initially operational pool of resources. Offers arrive one at a time. Acquisition decisions are irreversible, but assignments can be revised freely after failures. We evaluate the completed pool. Its resilience is the largest number of arbitrary resource failures after which all tasks can still be assigned to distinct qualified resources. The offline benchmark observes all offers before making any purchases.

\subsection{Main results}
The value of advance information depends on what the planner must guarantee. With a resilience target, the question is how much the planner must spend to avoid missing a feasible solution. With a strict spending limit, the question is how much of the attainable improvement the planner can secure. In both cases the planner knows the number $T$ of offers. Unless stated otherwise, each acquisition costs one unit and the arrival order is adversarial.

\paragraph{The cost of guaranteeing a target.}
Let $r_0$ denote the resilience of the initial pool, $k>r_0$ the target, and $\Delta=k-r_0$ the required improvement. Suppose each candidate qualifies for at most $d$ tasks and the planner receives no benchmark budget. A policy must reach the target whenever the full set of offers makes it feasible. Randomized policies must succeed with probability one. We compare expected spending with the minimum cost under full information. Over all task counts, initially operational pools and finite horizons, the optimal worst-case ratio is
\[
\gamma^*(d,\Delta)=
\begin{cases}
1 & d=1,\\
d\rho(\Delta) & d\geq2,
\end{cases}
\qquad\text{(Corollary~\ref{cor:tight-capability}).}
\]
For real $x\ge1$, define
\begin{equation}\label{eq:interpolation}
 \rho(x)=1+\frac H2+\frac{x-2^H}{2^{H+1}},\qquad H=\lfloor\log_2 x\rfloor .
\end{equation}
The coefficient is linear between successive powers of two and satisfies $\rho(2^H)=1+H/2$. For instance, $\rho(3)=7/4$. The specialist guarantee requires the advance promise that every nonempty offer is a specialist. With two qualifications per offer, the ratio already grows logarithmically in $\Delta$. The lower bound uses fixed feasible continuations of the same horizon to force purchases even against randomized policies facing an oblivious adversary (Theorem~\ref{thm:hierarchical-lower}).

For fixed task count $n$, Proposition~\ref{tasks} bounds the ratio independently of $\Delta$ and identifies two regimes with exact answers. Theorem~\ref{general} extends the unrestricted ratio to covering intersecting-supermodular demands. In this extension $d$ bounds the sum of each offer's singleton contributions, and one purchase may supply several units toward a group requirement.

\paragraph{How to recognize a dispensable offer.}
Hall's marriage theorem~\cite{hall1935} states that all tasks can be assigned to distinct qualified resources if and only if every group of tasks has at least as many eligible resources as tasks. Here we count each resource once if it qualifies for at least one task in the group. To withstand any $k$ failures, each nonempty group must therefore have at least $k$ more eligible resources than tasks. This condition suffices because deleting any $k$ resources leaves Hall's inequality intact for every group. It is necessary because failures can eliminate up to $k$ eligible resources from any one group. We call the number of additional eligible resources needed to meet this condition a group's \emph{shortfall}, taking zero if the condition already holds.

Our recursive bottleneck greedy algorithm tracks disjoint groups with the largest shortfalls within successive parts of the task set. It buys an offer if it serves a task in an active group and then refines the groups it affects. The key is that a constraint discarded during refinement remains redundant after \emph{every} future collection of purchases. Thus, after any prefix, the selected resources and the entire prefix admit exactly the same feasible continuations. The policy can safely reject an offer even when that offer would improve the margin of some task group. More precisely, let $P_t$ be the first $t$ offers and $X_t$ the purchases among them. For every $t$ and every set $Y$ of fresh resources, the uncapped policy satisfies
\[
 \res(\R_0\cup X_t\cup Y)\ge k
 \quad\Longleftrightarrow\quad
 \res(\R_0\cup P_t\cup Y)\ge k.
\]
This equivalence concerns feasibility without a spending cap. Each arrival requires at most $n(n+1)/2$ maximum-flow computations, where $n$ is the number of tasks (Proposition~\ref{prop:flows}).

To bound spending, let $L$ be the fewest additional specialists needed if a specialist for any task could be obtained on demand. Replacing each purchase in an offline optimum of cost $C^*$ by one specialist per qualification gives $L\leq dC^*$. Theorem~\ref{thm:rbg} shows that the recursive policy buys at most $\rho(\Delta)L$ resources. A group's mass is its number of specialists in a fixed minimum completion. Its shortfall cannot exceed either its mass or $\Delta$. When a group splits, we pay for the smaller side up to this cap. A binary digit-sum inequality bounds the resulting charges. To attain the bound between powers of two, the adversary uses more primary tasks than the target increment and removes auxiliary tasks only at the root. The policy runs in polynomial time without knowing $T$ or $d$ (Proposition~\ref{prop:flows}).

\paragraph{A split that forces a purchase.}
Consider three tasks $u,v,s$ with initial neighborhoods $\{1,2\}$, $\{1,3\}$ and $\{1,2,3\}$, respectively. The initial resilience is zero. The target is two, and there will be three offers, each with at most two qualifications. The first is a specialist for $s$. If the remaining offers are a candidate for $\{u,v\}$ and an empty offer, the first purchase is essential. The full task set needs two new neighbors. Buying both nonempty offers suffices, as every singleton then has at least three neighbors and every pair at least four.

Now suppose the remaining offers are separate specialists for $u$ and $v$. Each is necessary for its singleton constraint, and together they suffice without the first purchase. An online policy that always succeeds therefore spends three where two suffice. The recursive policy starts with the full task set as its unique block of shortfall two. After the first purchase the two singleton blocks $\{u\}$ and $\{v\}$ each have shortfall one. Section~\ref{subsec:hierarchical-lower} repeats this split at multiple scales and combines copies to obtain the factor $d$.

\paragraph{When advance information has no value.}
Fix the initial pool and target, and allow arbitrary candidate qualifications. For each task group $Q$, let $\bar p(Q)$ be the largest initial shortfall among its subsets, with $\bar p(\varnothing)=0$. An online policy without a supplied budget matches the offline minimum on every feasible sequence if and only if $\bar p$ is supermodular, that is, for all task groups $A$ and $B$,
\[
\bar p(A)+\bar p(B)\leq \bar p(A\cup B)+\bar p(A\cap B).
\]
This is also precisely the condition under which, for every feasible candidate set, the selections attaining the target are the spanning sets of a single matroid (Theorems~\ref{thm:universal-matroid} and~\ref{thm:online-optimality}). For $\Delta=1$ the test has a simple interpretation. There must be exactly one inclusion-minimal group with a positive shortfall. In the opening example both singleton groups have a shortfall, so the condition fails. When the condition fails, three sequences of a common length at most $4\Delta$ suffice to expose the loss. A violation of size $\eta>0$ on disjoint sets forces a cost ratio of at least $1+\eta/\Delta$ (Theorem~\ref{thm:online-optimality}).

\paragraph{How much extra budget guarantees the target?}
Now the planner receives an integer budget $B$ and must succeed with probability one ($\delta=0$) whenever the offline minimum is at most $B$. A multiplier $\beta\geq1$ limits spending to $\beta B$ on \emph{every} sequence, including infeasible ones. For $n\geq2$ tasks, unrestricted candidate qualifications and $B\geq2\Delta$, the smallest worst-case multiplier over horizons and initial pools of resilience $r_0$ is
\[
\max\{1,n\Delta/B\}
\qquad\text{(Theorem~\ref{thm:general-aug}).}
\]
Thus at $B=2\Delta$ the planner may need $n/2$ times the benchmark, whereas $B\geq n\Delta$ suffices without any increase. A separate bound captures the role of limited qualifications. When $d=2$ and $B=\Delta$, the optimal worst-case multiplier is $\Theta(\log(\Delta+1))$ (Corollary~\ref{cor:tight-capability} and the discussion following it).

For an individual initial pool $\R_0$, we select representative tasks that collectively intersect every group with a positive initial shortfall. Minimizing the sum of their task-wise deficits gives a polynomial-time computable bound $\Phi_k(\R_0)\leq n\Delta$. A greedy policy buys at most this many resources and reaches the target as soon as all offers seen so far would suffice. For $\Delta=1$, the bound counts the inclusion-minimal groups with a positive shortfall (Corollaries~\ref{cor:phi} and~\ref{cor:optimal-reps}, Theorem~\ref{thm:trg}).

\paragraph{How much resilience can a strict budget buy?}
With a hard limit of $1\leq b\leq T$ purchases, the objective is the gain in resilience above $r_0$. With no bound on the task count or the number of qualifications per offer, the optimal worst-case ratios of offline gain to expected online gain are
\[
\binom{T-1}{b-1}\quad\text{under adversarial order},
\qquad
\frac{1}{b}\binom{T}{b-1}\quad\text{under uniform random order}
\]
(Theorems~\ref{thm:adv} and~\ref{thm:ro}). The distinction is already visible with two purchases. Under adversarial order the ratio is $T-1$, while under random order it is $T/2$. The lower bounds exploit instances in which only a particular combination of offers produces any gain. For each fixed $b\geq2$, the same order of growth, $T^{b-1}$, arises in both models with only $O_b(\log T)$ tasks (Theorem~\ref{thm:compact}). The random-order lower bound approaches the stated supremum as the task dimension grows. For fixed $b$ and $d$, however, even an unbounded task count cannot force the ratio to grow with $T$. Positive gain requires covering at most $bd$ disjoint bottlenecks, so the planner can guess a cover using only the ways offers meet these groups (Proposition~\ref{prop:effective}).

With arbitrary positive costs, the optimal randomized ratio under adversarial order is $2^{T-1}$. For $T\geq2$, no deterministic policy has a finite worst-case ratio in this setting (Theorem~\ref{thm:weighted}). The exact random-order ratio for unequal costs remains open.

\begin{table}[htbp]
\centering
\caption{Guide to the main guarantees. The horizon $T$ is known. Costs are one and order is adversarial unless indicated. Strict-budget rows fix $T$ and compare offline gain to expected gain. Target rows range over finite horizons and require almost-sure success on eligible instances. Task counts and qualifications are unrestricted unless specified.}
\label{tab:map}
\small
\renewcommand{\arraystretch}{1.22}
\begin{tabular}{@{}p{.44\linewidth}p{.35\linewidth}l@{}}
\toprule
Setting & Worst-case guarantee & Result\\
\midrule
\multicolumn{3}{@{}l}{\emph{Strict budget, $1\le b\le T$ for unit costs}}\\
Adversarial order & $\binom{T-1}{b-1}$ & Thm.~\ref{thm:adv}\\
Uniform random order & $\binom{T}{b-1}/b$ (supremum) & Thm.~\ref{thm:ro}\\
Arbitrary positive costs & $2^{T-1}$ & Thm.~\ref{thm:weighted}\\
Fixed $b$ and $n$, either order & $O_{b,n}(1)$ & Prop.~\ref{prop:type}\\
Fixed $b$ and $d$, either order & $O_{b,d}(1)$ & Prop.~\ref{prop:effective}\\
\midrule
\multicolumn{3}{@{}l}{\emph{Supplied budget $B$, hard multiplier on all runs, success if $C^*\le B$}}\\
$\Delta=1$, $q$ bottlenecks, $B\ge2$ & $\max\{1,q/B\}$ & Cor.~\ref{cor:q-exact}\\
$n\ge2$, $B\ge2\Delta$, fixed $r_0$ & $\max\{1,n\Delta/B\}$ & Thm.~\ref{thm:general-aug}\\
$d=2$, $B=\Delta$ & $\Theta(\log(\Delta+1))$ & Cor.~\ref{cor:tight-capability}\\
\midrule
\multicolumn{3}{@{}l}{\emph{No supplied budget, expected cost relative to the offline minimum}}\\
Fixed pool and target & $1$ iff $\bar p$ is supermodular & Thm.~\ref{thm:online-optimality}\\
Specialists only & $1$ & Thm.~\ref{thm:specialist-opt}\\
$d\ge2$, $\Delta=2^H$ & $d(1+H/2)$ & Cor.~\ref{cor:tight-capability}\\
$d\ge2$, arbitrary $\Delta$ & $d\rho(\Delta)$ & Cor.~\ref{cor:tight-capability}\\
$d\ge n$, fixed task count & $n$ & Prop.~\ref{tasks}\\
\bottomrule
\end{tabular}
\end{table}

\subsection{Relation to prior work}\label{sec:related-work}
\paragraph{Robust assignment and fault-tolerant spanning.}
Laroche et al.~\cite{laroche2014interdiction} ask how many absences a fixed workforce can tolerate in a nurse assignment problem. They characterize this number by the minimum Hall margin. Our decision problem begins one step earlier, when the planner can still acquire resources. Adjiashvili, Bindewald and Michaels~\cite{adjiashvili2017nodes} select machines to tolerate any one vulnerable machine failure. Their edge-failure model~\cite{ear2016} instead purchases assignment edges to protect against the loss of a vulnerable edge. Bindewald~\cite[Chapter 4]{bindewald2017thesis} treats uniform $k$-node failures, including the robust Hall inequalities and polynomial-time feasibility testing. Our offline target problem is the all-vulnerable case with zero acquisition costs for initial resources. Those resources can still fail. Related models include edge failures in matching augmentation~\cite{hommelsheim2021secure} and explicitly specified failure scenarios in bulk-robust optimization~\cite{adjiashvili2015bulk}.

In matroid language, the surviving resources must span a transversal matroid. Bentert et al.~\cite[full version, Proposition 3]{bentert2025bases} use disjoint independent layers to bound the size of a fault-tolerant basis. Kundu, Nandi and Saurabh~\cite{kundu2026weighted} study weighted fault-tolerant bases and explicit failure scenarios. Dey and Kavitha~\cite{dey2026arborescence} study sparse sets preserving a minimum-cost basis after failures. Section~\ref{sec:augmentation} adapts the layer construction as an online baseline. The initial pool already fills one layer. The sharper bounds exploit the particular requirements of the assignment problem. The transversal matroid here records how many resources can be matched to distinct tasks. The matroid in Theorem~\ref{thm:universal-matroid} has a different purpose. When it exists, its spanning sets encode achievement of the resilience target. A sparse offline certificate alone does not tell a planner which expiring offers can safely be rejected.

\paragraph{Online covering and selection.}
Classical online set cover~\cite{alon2009online} and online primal--dual covering~\cite{buchbinder2009primaldual} reveal constraints over known variables. In the random-order set cover model of Gupta, Kehne and Levin~\cite{randomcover}, elements arrive in random order and sets remain available for purchase. Here the random permutation is of expiring purchase opportunities. Gupta and Levin~\cite{gupta2020cover} study online submodular cover on a fixed ground set. As the covering function evolves, the selected set must grow monotonically and achieve full coverage at every step. Theorem~\ref{thm:submod-target} also expresses our target as a submodular covering problem. Here the target is fixed, the available resources are revealed sequentially, and the planner must decide on each purchase at arrival. We require coverage at the end of the sequence whenever the target is feasible.

Set arrivals also arise in the semi-streaming model of Emek and Ros\'en~\cite{emek2016streaming}. Their algorithm stores a compact summary from which a cover can be extracted after processing the stream. In our model, observing and recording an offer is free, but using the resource later requires paying for it on arrival. Halld\'orsson and Rawitz~\cite{halldorsson2024cover} allow penalties for unmet requirements. Rawitz and Ros\'en~\cite{rawitz2021coverage} allow previously selected sets to be dropped in budgeted maximum coverage. Our purchases are irreversible even when the target reduces to covering disjoint task groups, as it does for one additional failure (Section~\ref{sec:structure}).

Under random order and unit costs, maximizing the gain is a secretary problem with a cardinality constraint. Matroid secretary algorithms~\cite{babaioff2007matroids} optimize additive weights. Feldman and Izsak~\cite{feldman2017team} address complementarities through the supermodular degree. Our upper bounds for a strict budget apply to normalized monotone integer rewards with unit-bounded marginal gains. The lower bounds show how explicit assignment graphs realize the hidden combinations that make selection difficult. Secretary algorithms for nonmonotone submodular objectives~\cite{guptasecretary} also use random arrivals. The obstruction here is complementarity even though the gain is monotone (Proposition~\ref{prop:nonsub}).

\paragraph{Other online models.}
Online connectivity augmentation starts with available links and reveals demand pairs~\cite{garg2026connectivity,long2026vertex,garg2026weightedaug} or cuts~\cite{hathcock2026geometric}. Each demand must be met immediately. Multistage matroid maintenance~\cite{gupta2014changing} trades acquisition costs against changing operating costs. Deletion-robust submodular maximization~\cite{duetting2022deletion} allows selection from a summary after deletions. Here the planner pays for every retained offer and may change only the assignment after failures.

Tzoumas, Jadbabaie and Pappas~\cite{resilientmax} optimize the value surviving an admissible deletion. For our matching rank $\nu$, write $s_k(A)=\min_{F\subseteq A,\,|F|\le k}\nu(A\setminus F)$. For an operational pool, $\res(A)=\max\{k\ge0:s_k(A)=n\}$ over integer $k$. Thus we fix the required surviving value at full assignment and ask how many failures it can withstand.

\paragraph{Structural tools.}
We use classical matroid and submodular optimization~\cite{edmonds1970submodular,lovasz1983submodular,schrijver2003combinatorial}, independent transversals~\cite{rado1942independence,mcdiarmid1975rado}, and uncrossing~\cite{frank2011connections}. In particular, the matroid on tasks in Theorem~\ref{thm:task-ground} is Whiteley's depth-$k$ hypergraph matroid~\cite{whiteley1989hypergraph}. Related offline problems include covering intersecting-supermodular functions by bipartite graphs~\cite{berczi2018supermodularity} and augmentation to Dulmage--Mendelsohn irreducibility~\cite{berczi2018dm}. The online arguments require two additional steps. We show when the ability to match the offline optimum forces a matroid representation. We also show how to discard constraints permanently under all future additions and bound the total cost of the resulting refinements.

\paragraph{Organization.}
Sections~\ref{sec:model} and~\ref{sec:problem} specify the assignment model and performance measures. Section~\ref{sec:exact} treats the strict budget. Sections~\ref{sec:structure} and~\ref{sec:augmentation} develop the structural tools and apply them to budget augmentation. Sections~\ref{sec:single-matroid} and~\ref{sec:bounded-capabilities} address exact optimality and the cost of limited information. Appendix~\ref{sec:proofs} collects supporting proofs, Appendix~\ref{sec:compact} gives lower bounds for smaller task systems, and Appendix~\ref{app:ro-example} illustrates the construction in Theorem~\ref{thm:ro}.

\section{Assignments, failures, and arrivals}
\label{sec:model}
The following notation recurs across the three performance guarantees. Sections~\ref{sec:structure} and~\ref{sec:bounded-capabilities} develop the structural quantities in the last three rows.
\begin{center}
\small
\begin{tabular}{@{}lp{0.76\linewidth}@{}}
\toprule
Symbol & Meaning\\
\midrule
$\J,n,T$ & Task set, number of tasks and number of offers\\
$\R_0,r_0$ & Initial resource pool and its resilience\\
$S_i,c_i,d$ & Capabilities and cost of candidate $i$, and the bound on $|S_i|$\\
$B,b$ & Monetary budget and unit-cost purchase limit, respectively\\
$k,\Delta$ & Target resilience and required increase $\Delta=k-r_0$\\
$V^*,C^*$ & Maximum offline gain within budget and minimum offline cost of attaining the target\\
$a_j$ & Initial shortfall for task $j$ relative to the target\\
$\Phi_k(\R_0)$ & Minimum total shortfall over representative task sets\\
$L$ & Minimum number of additional specialists needed if every type is available on demand\\
\bottomrule
\end{tabular}
\end{center}
\subsection{Tasks, resources, and feasible assignments}
\label{subsec:assignment}

Let $\J=\{1,\ldots,n\}$ denote the set of critical tasks, where $n\geq 1$. All tasks must be executable simultaneously. Each resource $i$ is associated with a capability set $S_i\subseteq\J$, indicating the tasks that it can execute. In the baseline model, each resource can execute at most one task at a time, and each task requires exactly one compatible resource. We refer to this as the unit-capacity model.

For a finite resource set $A$, define the bipartite eligibility graph
\begin{equation}
    G(A)=(\J\mathbin{\dot\cup}A,E(A)),
    \qquad E(A)=\{(j,i):i\in A,\ j\in S_i\}.
\end{equation}
Resources with identical capability sets are distinct vertices. Let $\nu(A)$ denote the cardinality of a maximum matching in $G(A)$. The system is operational with resource set $A$ if and only if $\nu(A)=n$. Equivalently, there exist binary assignment variables $y_{ij}$ satisfying
\begin{subequations}\label{eq:assignment}
\begin{align}
    \sum_{i\in A}y_{ij}&=1, &&j\in\J,\\
    \sum_{j\in\J}y_{ij}&\leq 1, &&i\in A,\\
    y_{ij}&=0, &&i\in A,\ j\notin S_i,\\
    y_{ij}&\in\{0,1\}, &&i\in A,\ j\in\J.
\end{align}
\end{subequations}
Thus, coverage of every task by at least one resource is necessary but not sufficient for operational feasibility: different tasks may compete for the same resource.

Let $\R_0$ be the initial resource pool, whose capabilities are known before the acquisition process begins. We assume that $\nu(\R_0)=n$. The cost of retaining these initial resources is sunk and does not count toward the additional acquisition budget. Initial resources are nevertheless subject to the same failure model as newly acquired resources.

\subsection{Fault tolerance and resilience}
\label{subsec:resilience}

We model resource unavailability as vertex deletion. A failure set $F\subseteq A$ represents resources that are simultaneously unavailable. The surviving pool is $A\setminus F$. Task assignments may be recomputed after observing $F$, without additional cost or delay in the baseline model. The identity of the unavailable resources need not be known when acquisition decisions are made.

\begin{definition}[$k$-resilience]\label{def:k-resilience}
For an integer $k\geq 0$, a resource pool $A$ is $k$-resilient if
\begin{equation}\label{eq:resilience-def}
    \nu(A\setminus F)=n,
    \qquad \forall F\subseteq A\text{ with } |F|\leq k.
\end{equation}
\end{definition}

For an operational pool $A$, define its resilience level by
\begin{equation}\label{eq:res-level}
    \res(A)=\max\{k\in\mathbb{Z}_{\geq 0}: A\text{ is }k\text{-resilient}\}.
\end{equation}
In particular, $\res(A)=0$ means that the system is operational but cannot tolerate every possible single-resource failure. The definition requires a feasible assignment for every failure set, not a single assignment that simultaneously serves all failure scenarios.

For a nonempty task subset $Q\subseteq\J$, let
\begin{equation}
    N_A(Q)=\{i\in A:S_i\cap Q\neq\varnothing\}
\end{equation}
denote its resource neighborhood.

The following robust Hall condition is standard for uniform resource-vertex failures; see Laroche et al.~\cite{laroche2014interdiction} and the formulation in Bindewald~\cite[Lemma 4.2.1]{bindewald2017thesis}. We include the proof to fix notation and derive the resilience formula.

\begin{proposition}[Hall characterization]\label{prop:hall}
A pool $A$ is $k$-resilient if and only if
\begin{equation}\label{eq:robust-hall}
    |N_A(Q)|\geq |Q|+k,
    \qquad \forall\,\varnothing\neq Q\subseteq\J.
\end{equation}
Consequently, for every operational pool $A$,
\begin{equation}\label{eq:hall-margin}
    \res(A)=\min_{\varnothing\neq Q\subseteq\J}
    \bigl(|N_A(Q)|-|Q|\bigr).
\end{equation}
\end{proposition}

\begin{proof}
If \eqref{eq:robust-hall} holds, removing any set of at most $k$ resources leaves at least $|Q|$ neighbors for each nonempty task subset $Q$. Hall's marriage theorem~\cite{hall1935} therefore guarantees a matching covering all tasks. Conversely, if \eqref{eq:robust-hall} fails for some nonempty $Q$, removing $\min\{k,|N_A(Q)|\}$ resources from $N_A(Q)$ leaves fewer than $|Q|$ neighbors. Hall's condition is violated, so the surviving pool cannot execute all tasks simultaneously. Equation~\eqref{eq:hall-margin} follows immediately.
\end{proof}

\begin{proposition}[Non-submodularity]\label{prop:nonsub}
The resilience function on additions to a fixed operational pool is monotone but is not generally submodular.
\end{proposition}
\begin{proof}
Consider two tasks and an initial pool containing one dedicated resource for each task. Acquiring an additional specialist for either task alone does not increase resilience, whereas acquiring both increases resilience from zero to one. The marginal gain of the second specialist is zero when acquired alone but one when the first is present, violating diminishing returns.
\end{proof}

\begin{lemma}[Unit marginal gain]\label{lem:unit}
For any operational pool $A$ and any resource $i\notin A$,
\[
0\leq \res(A\cup\{i\})-\res(A)\leq 1.
\]
\end{lemma}
\begin{proof}
For every nonempty $Q$, its Hall margin increases by exactly $\ind\{S_i\cap Q\neq\varnothing\}$. Taking the minimum preserves monotonicity, and evaluating the new margin at an old minimizing set bounds the increase by one.
\end{proof}

\paragraph{Matroid interpretation.}
Call a set of resources \emph{independent} if each can be assigned to a distinct task for which it is qualified. These sets form the independent sets of a \emph{transversal matroid} on the resources~\cite{edmonds1965transversals}. The \emph{rank} of a pool $A$ is the size of its largest independent subset, equivalently the maximum matching size $\nu(A)$. Since the initial pool $\R_0$ can execute all $n$ tasks, the matroid has rank $n$. A pool is \emph{spanning} if its rank is $n$, meaning that it can execute all tasks simultaneously. Thus~\eqref{eq:resilience-def} requires $A$ to remain spanning after any set of at most $k$ resources fails. This is the fault-tolerant matroid spanning problem with an initial pool already available.

\subsection{Online resource acquisition}
\label{subsec:arrivals}

The acquisition process takes place over $T$ candidate arrivals. Let $U=\{1,\ldots,T\}$ be a set of distinct candidate identities disjoint from $\R_0$, and let $\sigma$ be their arrival permutation. At arrival $t\in\{1,\ldots,T\}$, resource $\sigma(t)$ is revealed together with its capability set $S_{\sigma(t)}$ and acquisition cost $c_{\sigma(t)}>0$. Identities may be observed, but carry no information about unrevealed capabilities or costs. The decision-maker chooses
\begin{equation}
    x_t\in\{0,1\},
\end{equation}
where $x_t=1$ means that the resource is acquired and $x_t=0$ means that it is rejected. Both decisions are irrevocable: rejected resources cannot be recalled, and acquired resources cannot be returned to recover their acquisition costs.

Define the acquired set, total pool, and cumulative acquisition expenditure as
\begin{align}
    X_t&=\{\sigma(s):1\leq s\leq t,\ x_s=1\},\\
    A_t&=\R_0\cup X_t,\\
    C_t&=\sum_{s=1}^{t}c_{\sigma(s)}x_s.
\end{align}
Given a budget $B\geq 0$, a feasible online policy satisfies
\begin{equation}\label{eq:budget}
    C_t\leq B,\qquad t=1,\ldots,T,
\end{equation}
on every execution, including every realization of its internal randomization. Since costs are positive, the terminal budget constraint is equivalent to all prefix budget constraints.

An ordered instance is denoted by $\mathcal{I}=(\J,\R_0,B,U,(S_i,c_i)_{i\in U},\sigma)$. In the random-order model the underlying instance omits $\sigma$, which is sampled uniformly; the notation $\mathcal I$ is used for either case when the distinction is clear. The task set, initial pool, budget, and number of arrivals $T$ are known at the outset. At arrival $t$, the decision may depend on the revealed prefix $((\sigma(s),S_{\sigma(s)},c_{\sigma(s)}))_{s=1}^t$, previous decisions, and private random bits, but not on future offers. In the unit-cost specialization, $c_i=1$ for all candidates, so the budget is a cardinality limit.

\paragraph{Timing and scope.}
Acquired resources become usable immediately and remain in the acquired pool throughout the acquisition episode. Failures in this baseline are hypothetical scenarios used to evaluate the selected pool; actual temporary absences, departures, maintenance costs, and activation delays are not modeled as events during acquisition. We evaluate resilience at the end of the episode. Because the initial pool is operational and the acquired pool only grows, nominal feasibility holds at every prefix, but a positive target resilience need not hold at every prefix. This distinction separates proactive portfolio construction from dynamic resource maintenance.

\subsection{Arrival models}
\label{subsec:arrival-models}

We distinguish the following information models.
\begin{description}[leftmargin=!,labelwidth=3.4cm]
    \item[Adversarial order.] The sequence of offers is arbitrary. For randomized competitive analysis, we assume an oblivious adversary that fixes the sequence independently of the algorithm's realized random bits.
    \item[Random order.] An adversary fixes a finite multiset of candidate resources, including their capabilities and costs. The arrival sequence is a uniformly random permutation of the distinct candidate identities. The algorithm knows the number of arrivals $T$, but not the multiset itself.
\end{description}
The offline benchmark has access to the entire candidate pool in either model. No predictions about future arrivals or failures are assumed in the baseline problem.

\section{Acquisition objectives and performance measures}
\label{sec:problem}

We study two objectives. The first maximizes the gain in resilience under a strict spending limit. The second seeks to attain a prescribed resilience target at minimum cost. For the second objective, the planner may receive a benchmark budget or have to act without one. This distinction yields the three guarantees below. In all three settings the planner knows the horizon. Write $V^*$ for the maximum offline gain within budget and $C^*$ for the minimum offline cost of meeting the target.
\begin{center}
\small
\begin{tabular}{@{}lll@{}}
\toprule
Guarantee & Spending rule & Required outcome\\
\midrule
Maximize gain & $C_T\le B$ & $\mathbb E[V_\pi]\ge V^*/\gamma$\\
Augment budget & $C_T\le\beta B$ & Success with probability $\ge1-\delta$ if $C^*\le B$\\
Minimize cost & $\mathbb E[C_T]\le\gamma C^*$ if feasible & Almost-sure success if feasible\\
\bottomrule
\end{tabular}
\end{center}

\subsection{Budget-constrained resilience maximization}
\label{subsec:max-res}

Let $U=\{1,\ldots,T\}$ denote the candidate resource identities in a realized instance. The offline optimum is
\begin{equation}\label{eq:offline-max}
\begin{aligned}
    R^*(\mathcal{I},B)={}&\max_{X\subseteq U} &&\res(\R_0\cup X)\\
    &\text{subject to} &&\sum_{i\in X}c_i\leq B.
\end{aligned}
\end{equation}
Equivalently, by Proposition~\ref{prop:hall},
\begin{equation}\label{eq:offline-ilp}
\begin{aligned}
    \max_{x,k}\quad & k\\
    \text{subject to}\quad
    &\sum_{i=1}^{T}c_i x_i\leq B,\\
    &|N_{\R_0}(Q)|+\sum_{i=1}^{T}\ind\{S_i\cap Q\neq\varnothing\}x_i
      \geq |Q|+k, &&\varnothing\neq Q\subseteq\J,\\
    &x_i\in\{0,1\}, &&i=1,\ldots,T,\\
    &k\in\mathbb{Z}_{\geq0}.
\end{aligned}
\end{equation}
Here the binary variables in \eqref{eq:offline-ilp} are indexed by candidate identity, rather than arrival position. The offline decision-maker may optimize over the entire candidate pool without respecting arrival-time information constraints, but is subject to the same cumulative budget.

The online problem is to construct a feasible causal policy $\pi$ that maximizes $\res(A_T)$ relative to this offline optimum. To isolate the value of new acquisitions, define the initial resilience $r_0=\res(\R_0)$ and the incremental reward
\begin{equation}
    V_\pi(\mathcal{I},B)=\res(A_T)-r_0,
    \qquad V^*(\mathcal{I},B)=R^*(\mathcal{I},B)-r_0.
\end{equation}
A randomized policy is $\gamma$-competitive, with $\gamma\geq1$, if
\begin{equation}\label{eq:reward-cr}
    \mathbb{E}[V_\pi(\mathcal{I},B)]\geq
    \frac{1}{\gamma} V^*(\mathcal{I},B)
\end{equation}
for every instance in the specified arrival model. For adversarial order the expectation is over private randomization, and for random order it is over both the permutation and private randomization. Deterministic policies in adversarial order satisfy the same inequality without expectation. Instances with zero incremental offline reward impose no restriction beyond feasibility. When $r_0=0$, this definition reduces to the competitive guarantee for absolute resilience. Using incremental reward avoids crediting an algorithm for redundancy already present in the initial pool.

\subsection{Target attainment with budget augmentation}
\label{subsec:augmentation}

A manager may need to cover every job on a shift despite any two absences. Given a budget $B$, how much extra spending must the planner be allowed to guarantee this target whenever a planner with advance knowledge of the offers can attain it within $B$?

Let $k$ be the target resilience. We focus on integers $k>r_0$ because the initial pool already meets every target at or below its resilience $r_0$. With complete information about all candidates, the minimum acquisition cost of reaching the target is
\begin{equation}\label{eq:offline-min}
    C^*(\mathcal{I},k)=\min_{X\subseteq U}
    \left\{\sum_{i\in X}c_i:\res(\R_0\cup X)\geq k\right\},
\end{equation}
with $C^*(\mathcal{I},k)=+\infty$ if the target is infeasible. The maximum resilience attainable under budget $B$ is therefore the largest target whose minimum cost does not exceed $B$. Equivalently,
\begin{equation}
    R^*(\mathcal{I},B)=\max\{k\in\mathbb{Z}_{\geq0}:C^*(\mathcal{I},k)\leq B\},
\end{equation}
where $C^*(\mathcal{I},k)=0$ for $k\leq r_0$.

The online planner knows the target $k$ and a benchmark budget $B>0$. The planner learns about candidates as they arrive and receives neither the offline solution nor its cost. We seek the smallest budget multiplier $\beta\geq1$ that lets the planner reach the target with probability at least $1-\delta$ whenever the offline cost is at most $B$.

\begin{definition}[Budget augmentation]\label{def:augmentation}
For $\delta\in[0,1)$, an online policy achieves $(\beta,\delta)$ budget augmentation if it spends at most $\beta B$ on every execution and, for every instance satisfying $C^*(\mathcal{I},k)\leq B$,
\begin{equation}\label{eq:success-prob}
    \Pr\bigl(\res(A_T)\geq k\bigr)\geq1-\delta.
\end{equation}
The probability is with respect to the randomness specified by the arrival model and the policy. In particular, $\delta=0$ requires almost-sure success; for deterministic policies under adversarial order this is a guarantee on every feasible instance.
\end{definition}

The spending limit applies even when the target is infeasible. Only the success guarantee depends on whether the offline planner can meet the target within $B$.

For a given instance class, arrival model, and failure tolerance $\delta$, we call the smallest achievable worst-case multiplier the \emph{price of online resilience}. It can depend on the budget $B$, the number of tasks $n$, the initial resilience $r_0$, the target $k$, and restrictions on candidate qualifications.

\subsection{Target attainment without a supplied budget}\label{subsec:cost}
To study how the initial pool and candidate qualifications affect acquisition costs, we also consider a planner who knows the target but receives no benchmark budget. We compare the planner's spending directly with the minimum offline cost on each feasible instance.

\begin{definition}[Cost competitiveness without a supplied budget]\label{def:cost-cr}
The initial pool, target $k$, and horizon $T$ are known, but no feasible benchmark budget is supplied. A deterministic policy is $\gamma$-cost-competitive if, on every feasible instance ($C^*(\mathcal I,k)<\infty$), it attains the target and $C_T\leq\gamma C^*(\mathcal I,k)$. For randomized policies with guaranteed attainment, we require almost-sure success on every feasible instance and $\mathbb E[C_T]\leq\gamma C^*(\mathcal I,k)$. There is no benchmark-dependent expenditure constraint on infeasible instances.
\end{definition}
A lower bound on the cost ratio in this model need not hold for every supplied budget $B$, since a planner who knows $B$ can use it to guide acquisition decisions. A randomized policy with cost ratio one must spend exactly $C^*$ almost surely on every feasible instance, since each successful execution costs at least $C^*$.

\section{Resilience gains under a strict budget}
\label{sec:exact}
Throughout this section, $T\geq1$ is known, the task dimension is unrestricted, and the performance measure is incremental resilience. Let $\gamma_b^{\mathrm{adv}}(T)$ and $\gamma_b^{\mathrm{ro}}(T)$ be the infima of achievable worst-case competitive ratios for unit costs and budget $b\in\{1,\dots,T\}$ under adversarial and random order, respectively. If the actual budget is at least $T$, all candidates can be acquired; if it is less than one, the unit-cost offline reward is zero and the competitive guarantee is vacuous. For weighted costs, the worst case also ranges over positive costs and positive budgets.

\begin{lemma}[Dedicated initial pool]\label{lem:dedicated}
Suppose $\R_0$ consists of one dedicated resource for each task and no other resources. For every acquisition set $X$ and integer $k\geq0$,
\begin{equation}\label{eq:dedicated-multicover}
\res(\R_0\cup X)\geq k\quad\Longleftrightarrow\quad
\sum_{i\in X}\ind\{j\in S_i\}\geq k\quad\text{for all }j\in\J.
\end{equation}
In particular, positive resilience is equivalent to covering all tasks with the acquired resources.
\end{lemma}
\begin{proof}
For necessity, suppose $\res(\R_0\cup X)\geq k$. Applying Proposition~\ref{prop:hall} to each singleton $Q=\{j\}$ gives $1+|N_X(\{j\})|\geq 1+k$, since task $j$ has exactly one dedicated initial resource. Thus at least $k$ acquired resources are qualified for each task.

For sufficiency, suppose every task has at least $k$ acquired neighbors. Fix any nonempty $Q\subseteq\J$ and choose $j\in Q$. Since $N_X(\{j\})\subseteq N_X(Q)$, we have $|N_X(Q)|\geq k$. The tasks in $Q$ have exactly $|Q|$ distinct dedicated initial resources, all disjoint from $X$. Hence
\[
|N_{\R_0\cup X}(Q)|=|Q|+|N_X(Q)|\geq |Q|+k.
\]
The Hall inequalities~\eqref{eq:robust-hall} therefore hold for every nonempty $Q\subseteq\J$. By Proposition~\ref{prop:hall}, $\res(\R_0\cup X)\geq k$.
\end{proof}

\paragraph{Equivalence to set cover.}
For a dedicated initial pool, Lemma~\ref{lem:dedicated} with $k=1$ gives
\[
\res(\R_0\cup X)\geq 1
\quad\Longleftrightarrow\quad
\bigcup_{i\in X} S_i=\J.
\]
Thus, minimum-cost single-failure augmentation is a weighted set cover problem with universe $\J$, sets $S_i$, and weights $c_i$.

Bindewald~\cite[Lemma 4.3.1]{bindewald2017thesis} gives a Set Cover reduction for vulnerable nodes. In our model the supplied pool simplifies the reduction. Given any instance of unweighted Set Cover with a nonempty universe, create one task for each element of the universe and one dedicated initial resource for each task. For each available set, introduce a unit-cost candidate qualified for exactly the tasks corresponding to its elements. This construction takes polynomial time. By the equivalence above, a cover of size at most $b$ exists if and only if acquiring at most $b$ candidates yields resilience at least one. Since the decision version of Set Cover is NP-complete~\cite{karp1972reducibility}, offline minimum-cost acquisition is NP-hard even for $k=1$, unit costs, and a dedicated initial pool.

\paragraph{Completing an optimal prefix.}
The following observation underlies both unit-cost upper bounds. Let $v$ be a monotone integer-valued reward with each marginal in $\{0,1\}$. Pad an optimal solution to size $b$ by monotonicity. Suppose a policy has acquired exactly $b-1$ members of that solution and its remaining member has yet to arrive. Buying the first subsequent offer with strictly positive marginal, if any, guarantees the optimal reward. Indeed, removing the remaining member loses at most one unit. If one unit is missing, that member will restore it unless another offer has already done so. Lemma~\ref{lem:unit} gives precisely this property for resilience gain.

\subsection{Unit costs: exact adversarial ratio}
\begin{theorem}[Adversarial order]\label{thm:adv}
For all $T\geq b\geq1$,
\begin{equation}\label{eq:adv-exact}
\boxed{\gamma_b^{\mathrm{adv}}(T)=\binom{T-1}{b-1}.}
\end{equation}
For $1<b<T$, no deterministic policy has a finite competitive ratio over the unrestricted instance class. For $b=1$ or $b=T$, a deterministic optimal policy exists.
\end{theorem}
\begin{proof}
\emph{Upper bound.} Uniformly sample $b-1$ positions from $\{1,\ldots,T-1\}$ and acquire exactly those offers at their arrivals. After the last sampled position, acquire the first candidate, if any, that strictly increases the current resilience. For $b=1$ the sampling phase is empty and the greedy phase begins at the first arrival. The policy always respects the budget.

Fix an ordered instance and let $X^*\subseteq U$ be an optimal offline acquisition set with reward $V^*$. We may assume that $|X^*|=b$. Indeed, if $|X^*|<b$, we can add arbitrary candidates from $U\setminus X^*$ until the set contains exactly $b$ candidates, since $T\geq b$. Adding candidates cannot decrease the reward by monotonicity. It cannot increase the reward either, since the enlarged set remains within budget and $X^*$ was already optimal.

Let $s_1<\cdots<s_b$ denote the arrival positions of the candidates in $X^*$. Since $s_b\leq T$, the first $b-1$ positions all lie in $\{1,\ldots,T-1\}$. Let $E$ be the event that the policy samples exactly $\{s_1,\ldots,s_{b-1}\}$. Uniform sampling gives $\Pr(E)=\binom{T-1}{b-1}^{-1}$. On $E$, the first $b-1$ purchases are precisely the first $b-1$ members of $X^*$ in arrival order. The remaining optimal member arrives at $s_b$, so the completion observation gives $V_\pi=V^*$ on $E$. Since the reward is nonnegative on every outcome,
\[
\mathbb E[V_\pi]\geq \Pr(E)V^*
=\frac{V^*}{\binom{T-1}{b-1}}.
\]
By~\eqref{eq:reward-cr}, this policy has competitive ratio at most $\binom{T-1}{b-1}$.

\emph{Lower bound.} Consider $T-1$ numbered tasks and one additional task $g$, called the \emph{guard task}, so that $\J=\{1,\ldots,T-1\}\cup\{g\}$. Give each task exactly one dedicated initial resource. The guard task ensures that every policy earning positive reward must buy the final candidate.

All candidates cost one unit. Every instance begins with the same $T-1$ offers, in order: specialist $a_i$ is qualified only for task $i$, for $i=1,\ldots,T-1$. For each $(b-1)$-element subset $H\subseteq\{1,\ldots,T-1\}$, let the final candidate $f$ have capability set $S_f=\J\setminus H$. Thus $f$ is the only candidate qualified for $g$, and for each $i\in H$, only $a_i$ can cover task $i$. By Lemma~\ref{lem:dedicated}, positive reward requires all $b$ candidates in
\[
\{a_i:i\in H\}\cup\{f\}.
\]
These candidates cover every task and exhaust the budget, so this is the unique feasible purchase set with positive reward. Its reward is exactly one because $g$ has only one additional neighbor. Hence $V^*=1$.

Fix any randomized policy. Let $E_H$ be the event that its purchases before the final arrival are exactly $\{a_i:i\in H\}$. Since all instances share the same prefix, the distribution of these purchases is the same for every continuation. The events $E_H$ are mutually exclusive, so
\[
\sum_{H:\,|H|=b-1}\Pr(E_H)\leq 1.
\]
Among the $\binom{T-1}{b-1}$ choices, there is therefore some $H$ with $\Pr(E_H)\leq\binom{T-1}{b-1}^{-1}$. The adversary can fix this $H$ before the policy draws its random bits. On the resulting instance, success requires $E_H$ and the purchase of $f$. Consequently,
\[
\mathbb E[V_\pi]=\Pr(V_\pi=1)\leq\Pr(E_H)
\leq\frac{V^*}{\binom{T-1}{b-1}}.
\]
Thus no policy can have a competitive ratio smaller than $\binom{T-1}{b-1}$.

If $1<b<T$, there are at least two choices of $H$. A deterministic policy makes the same prefix purchases on every instance, so it earns zero on some instance with $V^*=1$. For $b=1$, buying the first strictly improving candidate is optimal by Lemma~\ref{lem:unit}. For $b=T$, buying every offer is optimal by monotonicity.
\end{proof}

\subsection{Unit costs: exact random-order ratio}
\begin{theorem}[Random order]\label{thm:ro}
For all $T\geq b\geq1$,
\begin{equation}\label{eq:ro-exact}
\boxed{\gamma_b^{\mathrm{ro}}(T)=\frac{1}{b}\binom{T}{b-1}.}
\end{equation}
The upper bound is attained by a policy with no private randomization. The lower bound is a worst-case supremum over finite task systems of unrestricted size; the construction can approach it arbitrarily closely.
\end{theorem}
\begin{proof}
\emph{Upper bound.} Acquire the first $b-1$ candidates, then acquire the first strictly improving candidate, if any. Fix the candidate instance and a padded optimum $X^*$ of size $b$. The first $b-1$ candidates form a uniform $(b-1)$-subset of the $T$ identities, so the probability that all belong to $X^*$ is
\[
\frac{\binom{b}{b-1}}{\binom{T}{b-1}}=\frac{b}{\binom{T}{b-1}}.
\]
On that event the remaining member of $X^*$ has not arrived, and the completion observation gives the full offline reward. This proves the upper bound. For $b=1$ it equals one, so assume $b\geq2$ for the lower bound.

\emph{Task construction.} Choose a prime $p>b+1$, and let $\mathbb F_p=\{0,1,\ldots,p-1\}$ denote the field of integers modulo $p$. All arithmetic involving field elements in this construction is performed modulo $p$. For each $b$-element subset $L\subseteq\mathbb F_p$ with $\sum_{\ell\in L}\ell\ne0$, create a task $J_L$. The initial pool contains one dedicated resource per task. A candidate with field label $z$ supports task $J_L$ exactly when $z\notin L$. The task system and initial pool are fixed before labels are drawn. For a collection of $b$ distinct labels $Z$, all tasks are covered if and only if $\sum_{z\in Z}z=0$: otherwise $J_Z$ is uncovered; if the sum is zero, every forbidden $L$ differs from $Z$, so $Z\setminus L\ne\varnothing$. No collection of fewer than $b$ distinct labels covers all tasks, since any such collection can be extended to a $(b-1)$-set and then to a $b$-set with nonzero sum (at least two possible final labels exist and at most one gives zero). Thus any acquisition set of fewer than $b$ identities has reward zero, even with repeated labels. By Lemma~\ref{lem:unit}, reward cannot exceed one for any acquisition set of size at most $b$. Appendix~\ref{app:ro-example} illustrates this construction for $b=2$ and $p=5$.

\emph{Planted instance distribution.} Choose a hidden $b$-subset $H$ of the $T$ identities uniformly. Conditional on $H$, draw the labels $(z_i)_{i\in U}$ uniformly from the hyperplane $\sum_{i\in H}z_i=0$ in $\mathbb F_p^T$. Independently draw the uniform arrival permutation. Let $E$ be the event that all labels are distinct and no other $b$-subset has label sum zero. Conditional on $H$, each collision event $z_i=z_j$ has probability $1/p$, since its defining linear form is not proportional to the planted constraint (for $b=2$ use that $p$ is odd). Similarly, for every $H'\ne H$ of size $b$, the coefficient vector of its sum is not proportional to that of $H$, so its sum is zero with probability $1/p$. The union bound gives
\begin{equation}\label{eq:ro-event}
\Pr(E)\geq 1-\frac{\binom T2+\binom Tb-1}{p}.
\end{equation}
Choose $p$ sufficiently large that this lower bound is positive. On $E$, the unique acquisition set of size at most $b$ yielding positive reward is $H$, and the offline reward equals one. Event $E$ depends on the planted instance and hidden identities but not the order, so conditioning preserves uniform arrival permutations.

\emph{Coupling.} Generate independent uniform reference labels $y_i$, independently of $H$, the permutation $\sigma$ and the policy's random bits $\omega$. Let $i^\star$ be the last member of $H$ in the permutation. Use the same order and random bits in both runs, changing just one label in the planted run:
\[
 z_i=y_i\quad(i\ne i^\star),\qquad z_{i^\star}=-\sum_{j\in H\setminus\{i^\star\}}y_j.
\]
For fixed $H$ and $\sigma$, each point of the planted hyperplane has probability $p^{-(T-1)}$, since the other $T-1$ coordinates are free. This probability is independent of $\sigma$, even though the coordinate we change depends on $\sigma$.

Let $P$ be the first $b-1$ reference purchases, if they exist. Before $i^\star$ arrives the observations and decisions agree in the two runs. To buy all of $H$ within budget, the policy must already have bought $H\setminus\{i^\star\}$ and nothing else. Thus success in buying $H$ implies that $P$ exists and $P\subseteq H$. Given $(y,\sigma,\omega)$, the set $P$ is fixed whenever it exists and $H$ is still uniform. Exactly $T-b+1$ possible hidden sets then contain $P$. If $P$ does not exist, the event is impossible. Consequently
\[
 \Pr(\text{buy all of }H)\leq
 \Pr(P\text{ exists and }P\subseteq H)
 \leq\frac{T-b+1}{\binom Tb}=\frac{b}{\binom T{b-1}}.
\]
\emph{Extracting a fixed instance.} Only now do we condition on $E$. On this event reward is the indicator of buying $H$, so
\[
\mathbb E[V_\pi\mid E]\leq\frac{b}{\Pr(E)\binom T{b-1}}.
\]
Averaging over the planted instances conditional on $E$ gives a fixed candidate instance of offline reward one with expected online reward at most the displayed bound, where expectation is now only over arrival order and private randomness. For every $\epsilon>0$ choose $p$ with $\Pr(E)>1-\epsilon$. Since arbitrary finite task dimensions are allowed, taking $\epsilon\downarrow0$ proves the lower bound. This argument is uniform over policies, including policies whose decisions depend on the known task system.
\end{proof}

\begin{corollary}[Value of random ordering]\label{cor:orders}
For $1\leq b\leq T$,
\[
\frac{\gamma_b^{\mathrm{adv}}(T)}{\gamma_b^{\mathrm{ro}}(T)}
=\frac{b(T-b+1)}{T}.
\]
Both ratios grow as $\Theta_b(T^{b-1})$ for fixed $b\geq2$, and are exponential in $T$ when $b/T$ tends to a constant strictly between zero and one.
\end{corollary}
\noindent\emph{Proof.} See Appendix~\ref{ec:cor:orders}.

\subsection{Nonuniform acquisition costs}
\begin{theorem}[Weighted adversarial order]\label{thm:weighted}
For arbitrary positive acquisition costs and a known horizon $T\geq1$, the optimal worst-case randomized competitive ratio under adversarial arrivals is $2^{T-1}$. The same expression is a valid upper bound under random order, without an assertion of tightness there. For $T\geq2$, no deterministic policy has a finite adversarial ratio on this weighted instance class.
\end{theorem}
\begin{proof}
\emph{Upper bound.} Independently mark each of the first $T-1$ positions with probability $1/2$. Acquire each marked candidate if affordable. At the last position, buy the candidate if it is affordable and strictly improves resilience. The policy is feasible for every realization. Fix an ordered instance and an optimum. With probability $2^{-(T-1)}$, the marked prefix is exactly the prefix of that optimum. On this event all marked offers fit. If the optimum includes the last candidate, its cost fits as well, and rejecting it only when its marginal gain is zero preserves the optimum reward. If the optimum excludes the last candidate, the reward is already optimal and cannot decrease. Thus the full reward is obtained on the event, proving the upper bound pointwise in order.

\emph{Lower bound.} Use the dedicated initial pool and specialist prefix in Theorem~\ref{thm:adv}. Set $B=T$, each prefix cost to one, and permit an arbitrary hidden subset $H\subseteq\{1,\ldots,T-1\}$. The final offer supports $\J\setminus H$ and costs $T-|H|>0$. To cover all tasks, the algorithm must acquire the final candidate and the specialists in $H$, at total cost exactly $T$. Any unnecessary acquisition makes this impossible. The offline reward is one, since $g$ has only one possible additional neighbor. The $2^{T-1}$ successful prefix-purchase events are mutually exclusive and have continuation-independent probabilities. Some fixed continuation has success probability at most $2^{-(T-1)}$. This also proves the deterministic impossibility when $T\geq2$.
\end{proof}

Appendix~\ref{sec:compact} gives lower bounds with fewer tasks. We now turn from maximizing the gain to guaranteeing a prescribed target.
\section{How task groups determine resilience}\label{sec:structure}
The preceding exact ratios exploit the ability of a resilience instance to encode a hidden combination of candidates. We now specialize classical matching, uncrossing and matroid tools to the Hall representation to obtain positive guarantees for restricted systems. The disjointness of inclusion-minimal tight sets is a standard uncrossing argument in the spirit of connectivity augmentation \cite{frank2011connections}; its application here identifies the effective elements of the one-level acquisition problem.

\subsection{Minimal tight Hall sets}
Let $A$ be any operational pool, $r=\res(A)$, and $h_A(Q)=|N_A(Q)|-|Q|$ for all $Q\subseteq\J$, including $h_A(\varnothing)=0$. Call a nonempty set $Q$ \emph{tight} if $h_A(Q)=r$. Let $\mathcal Q_A=\{Q_1,\ldots,Q_q\}$ be the family of inclusion-minimal nonempty tight sets. The exclusion of the empty set is essential: its margin is zero and, when $r=0$, it would otherwise be a trivial inclusion-minimal tight set.

\begin{theorem}[Minimal bottlenecks]\label{thm:bottlenecks}
The sets in $\mathcal Q_A$ are pairwise disjoint, so $1\leq q\leq n$. For any collection $X$ of new resources disjoint from $A$,
\begin{equation}\label{eq:bottleneck-cover}
\boxed{\res(A\cup X)\geq r+1\quad\Longleftrightarrow\quad
\forall \ell\in[q],\ \exists i\in X:\ S_i\cap Q_\ell\ne\varnothing.}
\end{equation}
For a single candidate $i$, the right-hand side is equivalent to a marginal resilience gain of exactly one.
\end{theorem}
\begin{proof}
The coverage function $Q\mapsto |N_A(Q)|$ is submodular, and subtracting the modular function $|Q|$ preserves submodularity. If two distinct inclusion-minimal nonempty tight sets $Q,Q'$ intersect, then
\[
2r=h_A(Q)+h_A(Q')\geq h_A(Q\cup Q')+h_A(Q\cap Q')\geq2r.
\]
The last inequality uses that both union and intersection are nonempty. Thus the intersection is itself tight, contradicting minimality since it is a proper subset of at least one of the two sets. Disjointness follows.

For every nonempty $Q$,
\[
h_{A\cup X}(Q)=h_A(Q)+\sum_{i\in X}\ind\{S_i\cap Q\ne\varnothing\}.
\]
Every non-tight set has margin at least $r+1$ and cannot obstruct the desired improvement. Each tight set needs at least one new neighbor. Every tight set contains an inclusion-minimal tight set, by finiteness. Hitting all minimal sets is therefore equivalent to hitting all tight sets. This proves \eqref{eq:bottleneck-cover}; the single-candidate statement follows from Lemma~\ref{lem:unit}.
\end{proof}

Consequently, the exact one-level offline augmentation problem, even with arbitrary positive acquisition costs, is weighted set cover over only $q$ effective elements. Candidate $i$ has effective capability set $\widetilde S_i=\{\ell:S_i\cap Q_\ell\ne\varnothing\}$. This application of the classical minimal-deficient-set covering argument works for an arbitrary operational initial pool, not just dedicated specialists. It applies at any resilience level. A candidate whose immediate gain is zero can still cover some bottlenecks and be essential for a later improvement. For multiple-level improvements, non-tight sets of the initial pool may become relevant; repeatedly solving one-level problems after discarding earlier offers is not justified as a general optimal online algorithm.

\subsection{Polynomial-time evaluation}
Polynomial-time feasibility testing for uniform node failures is known~\cite{laroche2014interdiction,bindewald2017thesis}. The following forced-cut formulation additionally identifies all inclusion-minimal tight task sets, as required by our online bottleneck algorithms.
\begin{proposition}[Resilience and minimal bottlenecks by minimum cuts]\label{prop:mincut}
The resilience and all inclusion-minimal nonempty tight task sets of an operational pool $A$ can be computed using at most $n$ maximum-flow/minimum-cut computations on directed networks with $n+|A|+2$ vertices and $O(n|A|+n+|A|)$ arcs, followed by polynomial-time set comparisons.
\end{proposition}
\noindent\emph{Proof.} See Appendix~\ref{ec:prop:mincut}.

The network constructed in Appendix~\ref{ec:prop:mincut}, with capacities $x_i$ on candidate-to-sink arcs and unit capacities on initial-resource-to-sink arcs, separates the Hall constraints of the offline integer program's linear relaxation for a given nonnegative rational fractional vector $x$. In this network choose each forcing capacity $M$ strictly larger than the sum of all finite (non-forcing) arc capacities, for example $M=1+n+|\R_0|+\sum_{i\in U}x_i$. This ensures that the large-capacity arcs never cross a minimum cut and has polynomial encoding length for rational input. This does not imply a polynomial-time exact integer optimizer. The online policies requiring a marginal gain can use Proposition~\ref{prop:mincut}; the layered policy below uses standard bipartite matching independence tests.

\subsection{Task-wise resilience and task replication}\label{subsec:taskwise}
The one-level result does not extend by simply repeating the bottleneck-covering rule. For example, start with one specialist for each of two tasks and target $k=2$. If two specialists for task~1 arrive before two specialists for task~2, the one-level rule rejects the second specialist for task~1. The first level is attained only on the third arrival, and the final arrival cannot repair the missing redundancy for task~1. Yet buying all four offers attains the target. We therefore evaluate acquisitions against the final target rather than the current resilience level.

For any operational pool $A$ and task $j\in\J$, define the \emph{task-wise resilience}
\begin{equation}\label{eq:task-res}
 \rho_j(A)=\min_{Q\subseteq\J:\,j\in Q}h_A(Q).
\end{equation}
In particular, $\res(A)=\min_{j\in\J}\rho_j(A)$, and Proposition~\ref{prop:mincut} evaluates each $\rho_j(A)$ by a single forced-task minimum cut.

\begin{theorem}[Task replication and matroid ranks]\label{thm:task-matroid}
For an operational pool $A$, let $\nu_j^{(m)}(A)$ denote the maximum matching size in the graph obtained by adding $m\geq0$ additional copies of task $j$ to the original tasks. Every copy has the same compatibility as $j$ and requires a distinct resource. Then
\begin{equation}\label{eq:rep-rank}
 \nu_j^{(m)}(A)=n+\min\{m,\rho_j(A)\}.
\end{equation}
Consequently, $\rho_j(A)$ is the largest number of additional copies of $j$ that can be executed simultaneously with all original tasks. For a fixed initial operational pool $\R_0$, the normalized improvement
\begin{equation}\label{eq:task-gain}
 g_j(X)=\rho_j(\R_0\cup X)-\rho_j(\R_0),\qquad X\subseteq U,
\end{equation}
is the rank function of a matroid on the candidate ground set $U$.
\end{theorem}
\noindent\emph{Proof.} See Appendix~\ref{ec:thm:task-matroid}.

In particular, $k$-resilience is equivalent to the ability to match all original tasks and $k$ additional copies of \emph{each task separately}. Each of the $n$ tests adds copies of just one task. Each $g_j$ is monotone submodular with marginal gains in $\{0,1\}$, whereas the global resilience is the pointwise minimum $\min_j\{\rho_j(\R_0)+g_j(X)\}$ and need not be submodular (Proposition~\ref{prop:nonsub}). The construction uses the fixed horizon only to give a uniform finite expansion; its rank tests depend solely on revealed resources.

\subsection{Exact submodular target representation}\label{subsec:submod-target}
For the remainder of the target-attainment analysis, let $k=r_0+\Delta$ with integer $\Delta\geq1$. Define the initial task-wise deficits and their sum by
\begin{equation}\label{eq:deficits}
 a_j=[k-\rho_j(\R_0)]_+,\qquad D_k(\R_0)=\sum_{j\in\J}a_j,
\end{equation}
where $[z]_+=\max\{z,0\}$. In particular, $0\leq a_j\leq\Delta$. Define the capped rank and aggregate progress functions by
\begin{equation}\label{eq:target-progress}
 \widehat g_j(X)=\min\{a_j,g_j(X)\},\qquad
 F_{k,R}(X)=\sum_{j\in R}\widehat g_j(X),\quad R\subseteq\J.
\end{equation}
Write $F_k=F_{k,\J}$ and $D_R=\sum_{j\in R}a_j$.

\begin{theorem}[Submodular target representation]\label{thm:submod-target}
Each $\widehat g_j$ is a matroid rank function, and $F_{k,R}$ is normalized, monotone, integer-valued and submodular for every $R\subseteq\J$. Moreover,
\begin{equation}\label{eq:target-equivalence}
 \res(\R_0\cup X)\geq k\quad\Longleftrightarrow\quad F_k(X)=D_k(\R_0).
\end{equation}
\end{theorem}
\noindent\emph{Proof.} See Appendix~\ref{ec:thm:submod-target}.

For implementation the capped rank requires only $k$ additional copies, since \eqref{eq:rep-rank} gives
\begin{equation}\label{eq:capped-match}
 \widehat g_j(X)=\nu_j^{(k)}(\R_0\cup X)-\nu_j^{(k)}(\R_0).
\end{equation}
This is also a direct representation as a contracted transversal matroid. Maximizing the progress function under a budget is not in general equivalent to maximizing resilience; only attainment of its full prescribed value is equivalent to the target. Thus this reformulation does not contradict the fixed-budget lower bounds.

\subsection{Representative tasks and structural compression}\label{subsec:representatives}
Define the family of initially deficient task sets and its inclusion-minimal members as
\[
 \mathcal D_k=\{\varnothing\ne Q\subseteq\J:h_{\R_0}(Q)<k\},
 \qquad \mathcal D_k^{\min}=\min_{\subseteq}\mathcal D_k.
\]
For $\Delta=1$, $\mathcal D_k^{\min}=\mathcal Q_{\R_0}$ consists of disjoint minimal tight sets. For larger $\Delta$, disjointness need not hold: with three tasks and three fully flexible initial resources, target $k=2$ gives $h_{\R_0}(Q)=3-|Q|$, so all three two-element task subsets are inclusion-minimal deficient sets and they overlap.

\begin{definition}[Representative task set]\label{def:representative}
A set $R\subseteq\J$ is representative for target $k$ if it intersects every member of $\mathcal D_k^{\min}$ (equivalently, every member of $\mathcal D_k$).
\end{definition}
\begin{theorem}[Universal representative characterization]\label{thm:representative}
A task set $R$ is representative if and only if, for every finite collection $X$ of new resources with unrestricted capability sets,
\begin{equation}\label{eq:rep-equivalence}
 \res(\R_0\cup X)\geq k\quad\Longleftrightarrow\quad
 \rho_j(\R_0\cup X)\geq k\quad\forall j\in R.
\end{equation}
Equivalently, for representative $R$, target attainment is exactly $F_{k,R}(X)=D_R$.
\end{theorem}
\noindent\emph{Proof.} See Appendix~\ref{ec:thm:representative}.

Define the structural parameter
\begin{equation}\label{eq:phi}
 \Phi_k(\R_0)=\min_{R\text{ representative}}\sum_{j\in R}[k-\rho_j(\R_0)]_+.
\end{equation}
This weighted hitting-set formulation can have exponentially many constraints. We will optimize it without enumerating the minimal deficient sets.
\begin{corollary}[Structural bounds]\label{cor:phi}
For $k=r_0+\Delta>r_0$,
\begin{equation}\label{eq:phi-bounds}
 \Delta\leq\Phi_k(\R_0)\leq D_k(\R_0)\leq n\Delta.
\end{equation}
For $\Delta=1$, $\Phi_{r_0+1}(\R_0)=|\mathcal Q_{\R_0}|=q$.
\end{corollary}
\noindent\emph{Proof.} See Appendix~\ref{ec:cor:phi}.

A candidate representative set can be verified in polynomial time without enumerating deficient sets: if $\J\setminus R$ is nonempty, test whether $\min_{\varnothing\ne Q\subseteq\J\setminus R}h_{\R_0}(Q)\geq k$. Use the forced-task cuts of Proposition~\ref{prop:mincut} restricted to tasks in $\J\setminus R$, retaining all resources. The empty complement passes automatically. The next subsection establishes that minimum-weight representatives can themselves be computed efficiently.

\subsection{A resilient matroid on tasks and optimal representative sets}\label{subsec:task-ground-matroid}
The apparent hitting-set optimization in \eqref{eq:phi} is polynomial-time solvable for this particular deficient-set family. Define
\begin{equation}\label{eq:task-independent}
 \mathcal I_k=\{I\subseteq\J: |N_{\R_0}(Q)|\geq |Q|+k
 \text{ for every }\varnothing\ne Q\subseteq I\}.
\end{equation}
These are precisely the task subsets that are already $k$-resilient using the initial resources, when only the tasks in the subset need to be executed. This independence system is on tasks, unlike the contracted transversal matroids on candidates in Theorem~\ref{thm:task-matroid}. It is a direct instance of Whiteley's depth-$k$ hypergraph matroid \cite{whiteley1989hypergraph}: take the initial resources as hypergraph vertices and take the labelled hyperedge $e_j=N_{\R_0}(\{j\})$ for task $j$. The union of the hyperedges indexed by $Q$ has cardinality $|N_{\R_0}(Q)|$, and the depth-$k$ independence condition is exactly \eqref{eq:task-independent}. Task labels distinguish repeated neighborhoods. We retain a direct exchange proof for completeness, including this labelled case; the application to optimal representative selection is given in Corollary~\ref{cor:optimal-reps}.
\begin{theorem}[Resilient task matroid]\label{thm:task-ground}
For any initial pool and integer $k\geq0$, $(\J,\mathcal I_k)$ is a matroid.
\end{theorem}
\noindent\emph{Proof.} See Appendix~\ref{ec:thm:task-ground}.

This is an instance of the general construction of matroids from intersecting submodular constraints \cite{schrijver2003combinatorial}; the direct proof identifies the tight blocks responsible for exchange.

\begin{corollary}[Polynomial-time optimal representatives]\label{cor:optimal-reps}
The minimum representative deficit is
\begin{equation}\label{eq:phi-greedy}
 \Phi_k(\R_0)=D_k(\R_0)-\max_{I\in\mathcal I_k}\sum_{j\in I}a_j,
\end{equation}
and a minimizing representative set can be computed in polynomial time.
\end{corollary}
\noindent\emph{Proof.} See Appendix~\ref{ec:cor:optimal-reps}.

Consequently the bound based on $\Phi_k$ is constructive, rather than an existence bound requiring an exponential search. The reduction of weighted representative selection to a complement of a maximum-weight independent set in the known depth-$k$ matroid is the relevant application here. In the one-level case this greedy construction is consistent with selecting one representative per minimal tight set.

\subsection{Offline tractability with few representatives}\label{subsec:offline-reps}
\begin{proposition}[Simultaneous matroid spanning]\label{prop:rep-offline}
For a known finite candidate pool $U$ and any representative set $R$, assume the target is feasible. The minimum-cost target-attainment problem is equivalent to minimum-cost simultaneous spanning of the matroids on $U$ with ranks $\widehat g_j$, $j\in R$. Given a representative set with at most two tasks, the optimum for arbitrary positive acquisition costs is computable in polynomial time.
\end{proposition}
\noindent\emph{Proof.} See Appendix~\ref{ec:prop:rep-offline}.

Polynomial time for weighted optimization is understood in the usual bit-complexity model for rational acquisition costs, or in the arithmetic/comparison-oracle model for general real costs. The weighted matroid greedy and dual matroid intersection algorithms are classical; the reduction identifies a sufficient structural condition for their use in robust acquisition. This is a tractability result conditional on having a small representative set; such sets of size at most two can also be found by enumerating all singletons and pairs and testing validity. General hardness for intersection of three matroids does not by itself establish hardness for this specific family of contracted transversal matroids.

\subsection{Strict budgets with limited qualifications}\label{sec:types}
Return to unit costs and a strict limit of $1\le b\le T$ purchases. Let $d\ge1$ be a known upper bound on the number of tasks per candidate. Taking $d=n$ imposes no restriction. Write
\[
 N(s,d)=\sum_{j=0}^{\min\{s,d\}}\binom{s}{j},
 \qquad H_b(m)=\binom{m+b-2}{b-1}.
\]
Here $N(s,d)$ counts subsets of size at most $d$ on $s$ elements, including the empty type. The number of multisets of size $b-1$ from $m$ types is $H_b(m)$.

\begin{proposition}[Guessing capability types]\label{prop:type}
For either arrival model a randomized policy achieves competitive ratio at most $H_b(N(n,d))$.
\end{proposition}
\begin{proof}
Sample a uniform multiset of $b-1$ capability types. Buy the earliest offers of each sampled type up to its multiplicity. Once all quotas are filled, buy the first subsequent offer increasing resilience, if any. For $b=1$ this last phase starts immediately.

Fix the order and pad an offline optimum to size $b$. With probability $1/H_b(N(n,d))$ the guess equals the type multiset of its first $b-1$ arrivals. On this event all quotas are filled strictly before the last optimal arrival. The purchased identities may differ from the optimal ones, but replacing resources by others of identical capability preserves every Hall margin. Thus the last optimal arrival completes an optimal set with the purchases already made. The completion observation in Section~\ref{sec:exact} now applies. The reward is nonnegative on all other outcomes. This argument holds for each order separately.
\end{proof}

\begin{proposition}[A bound independent of task count and horizon]\label{prop:effective}
For either arrival model a randomized policy achieves competitive ratio at most
\[
 b\,H_b\bigl(N(\min\{n,bd\},d)\bigr).
\]
In particular the worst-case ratio for fixed $b,d$ is bounded independently of both $n$ and $T$.
\end{proposition}
\begin{proof}
Compute the $q$ minimal tight sets of $\R_0$. By Theorem~\ref{thm:bottlenecks}, the first unit of gain requires hitting every one of them. A candidate hits at most $d$ because the sets are disjoint. If $q>bd$, even the offline gain is zero, so reject all offers.

Otherwise classify each offer by the subset of bottlenecks it hits. Apply the preceding multiset policy to these $N(q,d)$ possible types, buying in the final phase the first offer completing coverage if coverage is still incomplete. Assume $V^*>0$ and fix an order. A padded optimum covers all bottlenecks. Guessing its first $b-1$ effective types correctly ensures coverage by the time its last member arrives. Therefore
\[
 \mathbb E[V_\pi]\ge \frac{1}{H_b(N(q,d))}
 \ge \frac{V^*}{b\,H_b(N(\min\{n,bd\},d))},
\]
where $V^*\le b$ follows from Lemma~\ref{lem:unit}. The factor $b$ accounts for the fact that effective types certify only the first unit of gain.
\end{proof}
The planner can choose the smaller of these two bounds and the applicable unrestricted bound before the first arrival. The logarithmic task dimension in Theorem~\ref{thm:compact} therefore cannot force unbounded growth with $T$ at fixed $b$ if $d$ also stays bounded. Determining the sharp joint dependence on $n,d,b,T$ remains open.

\section{The cost of attaining a target with a supplied budget}\label{sec:augmentation}
We consider unit acquisition costs, integer benchmark budget $B\geq1$, a target integer $k>r_0$ and adversarial arrivals. A purchase limit $K$ is an integer and must hold pathwise, including on infeasible instances. When converting a purchase guarantee into a budget augmentation factor, we impose the convention $\beta\geq1$ of Definition~\ref{def:augmentation}. Unless otherwise stated, worst-case augmentation ranges over all horizons; lower bounds for a fixed horizon require it to be long enough to contain the specified construction (longer horizons may be padded by empty-capability offers).

\subsection{One additional resilience level}
\begin{theorem}[Bottleneck-aware acquisition]\label{thm:bottleneck-aug}
Let the target be $k=r_0+1$, and let $q=|\mathcal Q_{\R_0}|$. A deterministic policy attains the target whenever achievable from the full candidate pool, using at most $q$ acquisitions on every instance. In the known-budget model it has augmentation factor $\max\{1,q/B\}$. If every candidate supports at most $d\geq1$ tasks, then on every feasible instance the same policy incurs at most $d C^*(\mathcal I,k)$ acquisitions, without knowing a benchmark budget. For $B=1$ a different policy, acquiring the first candidate with positive marginal gain, guarantees the target with no augmentation.
\end{theorem}
\noindent\emph{Proof.} See Appendix~\ref{ec:thm:bottleneck-aug}.

\begin{corollary}[Exact one-level worst-case augmentation]\label{cor:q-exact}
For each operational initial pool with $q\geq2$ minimal bottlenecks and each $B\geq2$, the optimal worst-case augmentation for guaranteed success at target $r_0+1$ is $\max\{1,q/B\}$. For $q=1$ or $B=1$, augmentation one is sufficient. For $q\geq2$, $B\geq2$, a randomized policy guaranteeing success probability $1-\delta$ on every feasible instance must have purchase limit
\begin{equation}\label{eq:prob-aug}
K\geq1+\lceil(1-\delta)(q-1)\rceil.
\end{equation}
With unrestricted capabilities the lower bound holds for each fixed initial graph with these $q$ bottlenecks. For $\delta>0$ we claim only necessity.
\end{corollary}
\noindent\emph{Proof.} See Appendix~\ref{ec:cor:q-exact}.

For a dedicated initial workforce, $q=n$; thus Corollary~\ref{cor:q-exact} gives the exact multiplier $\max\{1,n/2\}$ for budget two. The guarantee uses only the initial bottleneck family and does not require forecasting future candidates.

\subsection{General target resilience: a layered rank preserver}
Let $\mathcal M$ be the transversal matroid on the initial resources and all candidate identities, with rank $n$. Its independence oracle can be implemented via bipartite matching on the currently revealed graph. The following algorithm adapts the disjoint layers in the proof of Proposition~3 of the full version of Bentert et al.~\cite{bentert2025bases}. Dey and Kavitha \cite{dey2026arborescence} also study offline fault-tolerant preservation of minimum-cost matroid bases. We process the initial resources first, then assign candidates irrevocably to a layer at arrival. The algorithm does not require knowing the unrevealed part of the matroid: independence of the current set depends only on its revealed capabilities.

\begin{theorem}[Layered selection]\label{thm:layers}
For any integer target $k>r_0$, a deterministic policy using at most $kn$ new acquisitions on every execution attains $k$-resilience whenever the full candidate pool attains it. In fact the untruncated layered policy preserves the matching rank after any $k$ resource deletions at every prefix. Its known-budget augmentation is at most $\max\{1,kn/B\}$.
\end{theorem}
\noindent\emph{Proof.} See Appendix~\ref{ec:thm:layers}.

\subsection{Target-aware rank greedy for multiple levels}\label{subsec:trg}
Fix a representative set $R$ computed solely from the initial graph and $k$. The following algorithm evaluates offers against the final target, rather than requiring an immediate gain in global resilience.
\begin{quote}
\textbf{Target-aware rank greedy (TRG).} Set $X_0=\varnothing$. On arrival of candidate $i=\sigma(t)$, acquire it if $F_{k,R}(X_{t-1}\cup\{i\})>F_{k,R}(X_{t-1})$, and otherwise reject it. Once $F_{k,R}=D_R$, reject all remaining offers.
\end{quote}
Let $P_t=\{\sigma(s):1\leq s\leq t\}$ denote the complete candidate prefix (not including the initial pool).
\begin{theorem}[Prefix preservation and structural augmentation]\label{thm:trg}
TRG satisfies, for every prefix and every arrival sequence,
\begin{equation}\label{eq:trg-prefix}
 F_{k,R}(X_t)=F_{k,R}(P_t).
\end{equation}
In particular, $\res(\R_0\cup X_t)\geq k$ if and only if $\res(\R_0\cup P_t)\geq k$. The policy purchases at most $D_R$ resources on every instance, including infeasible instances. Under unit costs its known-budget augmentation is at most $\max\{1,D_R/B\}$. Taking the minimizing representative set from Corollary~\ref{cor:optimal-reps} gives the polynomial-time guarantee
\begin{equation}\label{eq:trg-aug}
 \boxed{\beta\leq\max\{1,\Phi_k(\R_0)/B\}\leq\max\{1,n\Delta/B\}.}
\end{equation}
\end{theorem}
\begin{proof}
By Theorem~\ref{thm:submod-target}, a candidate rejected at its arrival has zero marginal gain in a monotone submodular function. Its marginal gain remains zero at every superset of the then-acquired set. At prefix $t$, adding all previously rejected candidates to $X_t$ in any order therefore leaves $F_{k,R}$ unchanged. This proves \eqref{eq:trg-prefix}, and Theorem~\ref{thm:representative} proves the target equivalence. The stopping rule is consistent with the same argument because $D_R$ is an upper bound on progress. Every purchase increases integer progress by at least one, from zero initially to at most $D_R$. Hence the hard cost bound holds even on infeasible instances. If an offline set of cost at most $B$ attains the target, so does the entire candidate pool, and hence so does TRG. Equation~\eqref{eq:trg-aug} follows by minimizing over representatives and applying Corollary~\ref{cor:phi}.
\end{proof}
For $R=\J$, TRG is polynomial-time and costs at most $D_k(\R_0)\leq n\Delta$, which improves the $kn$ layered bound when $r_0>0$ (and can improve it even when $r_0=0$). Corollary~\ref{cor:optimal-reps} computes a minimum-weight representative set in polynomial time, so the stronger bound $\Phi_k$ is attained by an efficient implementation. Each marginal test can be performed by testing for an augmenting path after adding the arriving resource to each of the capped matching graphs in \eqref{eq:capped-match}. One may instead compute the task-wise minima by forced cuts in the original graph. This latter implementation is polynomial in the graph size and encoding length of $k$ even if $k$ is extremely large. The rank-preservation property here is for capped task-wise ranks, not preservation of the original matching rank under every failure set as in Theorem~\ref{thm:layers}. Indeed, equality of the sums in \eqref{eq:trg-prefix} also implies equality term by term by monotonicity.

\subsection{Fully flexible initial pools}\label{subsec:flexible}
A structural bound need not be tight. Consider $n+r_0$ initial resources, all compatible with every task. Then for nonempty $Q$, $h_{\R_0}(Q)=n+r_0-|Q|$ and $\rho_j(\R_0)=r_0$ for every $j$. If $1\leq\Delta\leq n$, the inclusion-minimal deficient sets are exactly all subsets of size $n-\Delta+1$. A representative set must have at least $\Delta$ tasks and any $\Delta$ suffice, so $\Phi_k(\R_0)=\Delta^2$ rather than $D_k(\R_0)=n\Delta$. More generally $\Phi_k(\R_0)=\Delta\min\{n,\Delta\}$, since for $\Delta>n$ the minimal deficient sets are singletons. For $\Delta\leq n$ we can nevertheless do strictly better than the representative bound when $\Delta>1$.

\begin{theorem}[Single-matroid reduction and optimal online acquisition]\label{thm:flexible}
For a fully flexible initial pool of $n+r_0$ resources and $1\leq\Delta\leq n$,
\begin{equation}\label{eq:flexible-rank}
 \res(\R_0\cup X)\geq r_0+\Delta\quad\Longleftrightarrow\quad\nu(X)\geq\Delta,
\end{equation}
where $\nu(X)$ is the matching rank of newly acquired resources into the original tasks. Under unit costs, a deterministic online policy attains the target with exactly $\Delta$ purchases on every feasible instance, which equals the offline optimum. On infeasible instances it makes at most $\Delta$ purchases.
\end{theorem}
\noindent\emph{Proof.} See Appendix~\ref{ec:thm:flexible}.

The reduction is to spanning a single truncated transversal matroid. We do not assert \eqref{eq:flexible-rank} for $\Delta>n$, since $\nu(X)\leq n$ while higher target resilience can be feasible. This tractable class demonstrates that flexibility of the initial pool can remove the online information disadvantage, without any stochastic assumptions about arrivals.

\subsection{Matching lower bounds and the small-budget regime}
\begin{theorem}[Worst-case price at a prescribed initial resilience]\label{thm:general-aug}
Fix $n\geq2$, an integer $r_0\geq0$, target $k=r_0+\Delta$ with $\Delta\geq1$, and integer benchmark budget $B\geq2\Delta$. For unit costs and adversarial arrivals, the optimal worst-case augmentation for guaranteed success over all initial pools of resilience exactly $r_0$ is
\begin{equation}\label{eq:general-aug}
 \boxed{\beta^*(n,r_0,k,B,0)=\max\{1,n\Delta/B\}.}
\end{equation}
This is a worst-case-over-horizons result; the lower bound holds for any horizon at least $n\Delta$ by padding. More generally, for $\Delta<B<2\Delta$, set $s=B-\Delta$; for $B\geq2\Delta$, set $s=\Delta$. In both regimes a randomized policy with success guarantee $1-\delta$ must have purchase limit
\begin{equation}\label{eq:general-prob}
 K\geq\Delta+s\lceil(1-\delta)(n-1)\rceil.
\end{equation}
For this latter bound the required horizon is at least $s(n-1)+\Delta$.
\end{theorem}
\begin{proof}
Use $n-1$ numbered tasks and guard task $g$, with $r_0+1$ distinct dedicated initial resources per task. The initial resilience is exactly $r_0$, by singleton Hall margins. For this pool, target $r_0+\Delta$ is equivalent to acquiring at least $\Delta$ compatible new resources for every task. Necessity follows from singleton margins; sufficiency follows since every nonempty $Q$ has at least $\Delta$ new neighbors and its initial margin is $r_0|Q|\geq r_0$.

Let $s=\min\{\Delta,B-\Delta\}\geq1$. The common prefix has $s$ specialist offers for each numbered task. There are $\Delta$ final offers: $\Delta-s$ universal candidates and $s$ candidates each supporting all tasks except one unknown numbered task $j$. All costs are one. The guard's only candidate neighbors are the $\Delta$ final offers; task $j$ has only its $s$ specialists and the $\Delta-s$ universal candidates. The offline policy acquires all $\Delta$ final candidates and the $s$ specialists for $j$, achieving the target at cost $\Delta+s\leq B$.

For any realization of prefix purchases, a successful policy must acquire all final candidates and all specialists for $j$. If $K<\Delta$, success is impossible. Otherwise at most $\lfloor(K-\Delta)/s\rfloor$ numbered tasks can have all required specialists acquired while preserving room for the final offers. Uniformly averaging the unknown $j$ gives success probability at most $\min\{1,\lfloor(K-\Delta)/s\rfloor/(n-1)\}$. This distribution is over fixed continuations of the same prefix and is independent of the policy's random bits, proving \eqref{eq:general-prob} against an oblivious adversary. For $\delta=0$ and $B\geq2\Delta$, this forces $K\geq n\Delta$, matching Theorem~\ref{thm:trg}. The convention $\beta\geq1$ gives \eqref{eq:general-aug}.
\end{proof}
The exact formula in Theorem~\ref{thm:general-aug} concerns a supplied benchmark and unrestricted candidate capability sizes. Its forcing construction uses candidates of size $n-1$ when $B\geq2\Delta$ (and can use size $n$ when $\Delta<B<2\Delta$). It is not an exact bound for each fixed $d$ and should not be identified with the unknown-benchmark characterization in Corollary~\ref{cor:tight-capability}. When $r_0=0$ the theorem gives the worst-case formula $\max\{1,nk/B\}$. The same expression holds when the worst case ranges over all initial pools with $r_0<k$ and $B\geq2k$, since $n(k-r_0)\leq nk$ and the class includes $r_0=0$. For $n=1$, buying compatible candidates until the target is reached is optimal. For $B<\Delta$, no instance with prescribed initial resilience is feasible (Lemma~\ref{lem:unit}). For the dedicated initial pool used above and $B=\Delta$, every candidate in an optimum must support every task; buying the first $\Delta$ universal candidates suffices. This last observation is specific to dedicated initial pools. For guaranteed success the general case $\Delta\leq B<2\Delta$ remains open beyond one level. For positive error probability, even the one-level lower bound in Corollary~\ref{cor:q-exact} is only a necessary condition.

\section{When can online acquisition match the offline optimum?}\label{sec:single-matroid}
The preceding rank-sum formulation works for every initial operational pool, but a sum of ranks generally requires multiple purchases before global resilience improves. We now characterize when a single acquisition matroid suffices for unrestricted candidate capabilities. All statements in this section fix the initial pool $\R_0$, $r_0=\res(\R_0)$, and $k=r_0+\Delta$ with $\Delta\geq1$.

\subsection{Deficit envelopes and an exact characterization}
Define the initial deficit $p$ and its monotone envelope $\bar p$ by
\begin{equation}\label{eq:deficit-envelope}
 p(Q)=[k-h_{\R_0}(Q)]_+\quad(Q\ne\varnothing),\qquad
 p(\varnothing)=0,\qquad
 \bar p(Q)=\max_{P\subseteq Q}p(P).
\end{equation}
The envelope is normalized, nonnegative, integer-valued and monotone, and $\bar p(\J)=\Delta$. By the robust Hall characterization, the target is attained exactly when $|N_X(Q)|\geq p(Q)$ for every $Q$. Since $N_X(P)\subseteq N_X(Q)$ for $P\subseteq Q$, this is equivalent to
\begin{equation}\label{eq:envelope-target}
 |N_X(Q)|\geq\bar p(Q)\quad\forall Q\subseteq\J.
\end{equation}
In fact the capped global improvement has the representation
\begin{equation}\label{eq:capped-global}
 f(X):=\min\{\Delta,\res(\R_0\cup X)-r_0\}
 =\Delta-\max_{Q\subseteq\J}\{\bar p(Q)-|N_X(Q)|\}.
\end{equation}
To verify this equality, first express the remaining deficit $[k-\res(\R_0\cup X)]_+$ as $\max_Q\{p(Q)-|N_X(Q)|\}$, where the empty set contributes zero. Replacing $p$ by $\bar p$ does not change the maximum: for each $Q$, a maximizing $P\subseteq Q$ in \eqref{eq:deficit-envelope} gives $\bar p(Q)-|N_X(Q)|\leq p(P)-|N_X(P)|$.

The following classical Rado-type rank construction will also be used for restricted candidate classes. It is stated and proved explicitly to make the sufficiency argument self-contained; the necessity of a supermodular envelope for universal target representability is established separately below.
\begin{lemma}[Rank induced by a supermodular requirement]\label{lem:supermod-rank}
Let $u:2^\J\to\mathbb Z_{\geq0}$ be normalized, monotone and supermodular, with $U_0=u(\J)$. For any finite ground set of candidate resources, define
\begin{equation}\label{eq:requirement-rank}
 r_u(X)=\min_{Q\subseteq\J}\{U_0-u(Q)+|N_X(Q)|\}.
\end{equation}
Then $r_u$ is a matroid rank function. A set $X$ has rank $U_0$ precisely when $|N_X(Q)|\geq u(Q)$ for every $Q\subseteq\J$.
\end{lemma}
\noindent\emph{Proof.} See Appendix~\ref{ec:lem:supermod-rank}.

Equivalently, the complement function $b(P)=U_0-u(\J\setminus P)$ is an integral polymatroid rank on tasks. The independent candidate sets are those admitting an assignment of every candidate to one compatible task such that the assigned counts $z_j$ satisfy $\sum_{j\in P}z_j\leq b(P)$ for every $P$. This follows from the independent-transversal theory of Rado \cite{rado1942independence} and its polymatroid extension \cite{mcdiarmid1975rado,schrijver2003combinatorial}. Equation~\eqref{eq:requirement-rank} is its associated rank formula; the proof in Appendix~\ref{ec:lem:supermod-rank} is direct.

\begin{theorem}[Universal single-matroid characterization]\label{thm:universal-matroid}
The following are equivalent:
\begin{enumerate}[label=(\roman*),leftmargin=*]
 \item For every finite candidate ground set $U$ whose full pool can attain the target, $\{X\subseteq U:\res(\R_0\cup X)\geq k\}$ is the family of spanning sets of a matroid on $U$.
 \item The monotone deficit envelope $\bar p$ is supermodular on $2^\J$.
 \item For every finite candidate ground set $U$, the capped improvement $f$ in \eqref{eq:capped-global} is a matroid rank function (equivalently, it is submodular).
\end{enumerate}
Under these conditions the rank on $U$ is $\Delta$ whenever $U$ is feasible. The quantification permits arbitrary capability sets and arbitrarily many distinct candidates with the same capabilities.
\end{theorem}
\begin{proof}
If (ii) holds, Lemma~\ref{lem:supermod-rank} with $u=\bar p$, $U_0=\Delta$, and \eqref{eq:capped-global} imply (iii). Since $f(X)=\Delta$ exactly at the target, (iii) implies (i). The equivalence between submodularity and matroid rank in (iii) follows from normalization, monotonicity, integrality and the unit marginal gain property of Lemma~\ref{lem:unit}.

For (i)$\Rightarrow$(ii), construct a finite ground set $U$ containing $\Delta$ distinct specialists per task and $\Delta$ further universal candidates, each compatible with all tasks. The universal candidates attain the target by themselves, and no set of fewer than $\Delta$ candidates does so by Lemma~\ref{lem:unit}. Thus the matroid $M$ promised by (i) has rank $\Delta$, and the universal candidates constitute a basis. For any $X\subseteq U$, the minimum number of universal candidates outside $X$ needed to attain the target is $[k-\res(\R_0\cup X)]_+$: every such candidate raises every nonempty Hall margin by one. Enough unused universal candidates exist because $f(X)$ is at least the number of universal candidates already in $X$. In a matroid, a set can be extended to a spanning set using exactly its rank deficiency many elements of a fixed basis outside the set. Hence
\[
 \rank_M(X)=\Delta-[k-\res(\R_0\cup X)]_+=f(X).
\]
For $P\subseteq\J$, let $E(P)$ consist of all $\Delta$ designated specialists for each task of $P$ (not the further universal candidates). Every task subset meeting $P$ receives at least $\Delta$ new neighbors; all other subsets receive none. Consequently
\[
 \rank_M(E(P))=\Delta-\bar p(\J\setminus P).
\]
The map $E$ preserves unions and intersections. Submodularity of $\rank_M$ therefore implies submodularity of $P\mapsto\Delta-\bar p(\J\setminus P)$, or equivalently supermodularity of $\bar p$. This proves necessity.
\end{proof}

\begin{proposition}[Disjoint-set criterion]\label{prop:disjoint-envelope}
The envelope $\bar p$ is supermodular if and only if it is superadditive on disjoint task subsets, i.e., $\bar p(P\cup Q)\geq\bar p(P)+\bar p(Q)$ for all $P\cap Q=\varnothing$.
\end{proposition}
\noindent\emph{Proof.} See Appendix~\ref{ec:prop:disjoint-envelope}.

For an explicitly represented initial graph and a binary-encoded target, recognition of supermodularity of $\bar p$ is in $\mathrm{coNP}$. A negative certificate consists of two disjoint sets violating the inequality in Proposition~\ref{prop:disjoint-envelope}. For nonempty $D$, evaluate $\bar p(D)$ as $[k-\min_{\varnothing\ne Q\subseteq D}h_{\R_0}(Q)]_+$ using at most $|D|$ forced cuts (Proposition~\ref{prop:mincut}). Thus the three values can be checked with at most $2n$ flows. Finding a violation in polynomial time remains open here. A failure of the universal condition still permits matroid representations on restricted candidate pools.

\subsection{Characterization of universal online optimality}\label{subsec:online-optimality}
\begin{corollary}[Optimal acquisition under the envelope condition]\label{cor:single-online}
If $\bar p$ is supermodular, then for unit costs and arbitrary arrival order, the policy that acquires a candidate precisely when it increases current resilience, stopping at $k$, attains the target on every feasible instance with exactly $\Delta$ purchases, which is optimal. At every prefix $t$, it satisfies $f(X_t)=f(P_t)$, where $P_t$ denotes the full candidate prefix. On infeasible instances it purchases at most $\Delta$ resources.
\end{corollary}
\noindent\emph{Proof.} See Appendix~\ref{ec:cor:single-online}.

The converse concerns the cost guarantee in Section~\ref{subsec:cost}. A single policy must succeed and incur exactly the offline minimum cost on every feasible sequence, across all horizons. The policy knows the horizon. Randomized policies must meet both requirements almost surely.
Define the maximum violation on disjoint sets by
\[
 \eta_k(\R_0)=\max_{A,B\subseteq\J:\,A\cap B=\varnothing}
 \bigl(\bar p(A)+\bar p(B)-\bar p(A\cup B)\bigr).
\]
It is nonnegative by the empty-set choice and vanishes exactly under the condition in Proposition~\ref{prop:disjoint-envelope}.

\begin{theorem}[Universal online optimality and a quantitative converse]\label{thm:online-optimality}
For unrestricted candidate capabilities, unit costs and adversarial order, a universally offline-optimal online acquisition policy in the cost-competitive variant exists if and only if $\bar p$ is supermodular. More precisely, if $\eta=\eta_k(\R_0)>0$, then every policy guaranteeing almost-sure attainment on all feasible sequences has expected cost at least $\Delta+\eta$ on a fixed instance with $C^*=\Delta$ and horizon at most $4\Delta$. Its worst-case cost ratio is therefore at least $1+\eta/\Delta$.
\end{theorem}
\begin{proof}
Sufficiency follows from Corollary~\ref{cor:single-online}. For necessity, take any disjoint violating sets $A,B$ and put
\[
 a=\bar p(A),\qquad b=\bar p(B),\qquad c=\bar p(A\cup B),\qquad D=\J\setminus(A\cup B).
\]
Here $a+b>c\ge\max\{a,b\}$ and $c\le\Delta$. Write $S^m$ for $m$ distinct offers with capability set $S$. Use three fixed sequences of common length $T=2\Delta+a+b\le4\Delta$, padding on the right with empty offers and assigning identical identities at equal positions.
\[
\begin{array}{ccl}
 1 & D^\Delta\,\J^c & \text{forces at least $\Delta-c$ early purchases},\\
 2 & D^\Delta\,A^a\,B^b & \text{forces all $a+b$ middle purchases},\\
 3 & D^\Delta\,A^a\,B^b\,\J^\Delta & \text{admits a final optimum of size $\Delta$}.
\end{array}
\]
In sequence 1, buying $\Delta-c$ offers of type $D$ and all $c$ universal offers suffices. Sets meeting $D$ gain $\Delta$ neighbors, and every other set requires at most $c$. Any successful policy needs at least $\Delta$ useful purchases by Lemma~\ref{lem:unit}, so at least $\Delta-c$ must occur in the common first phase. If $D$ is empty then $c=\Delta$ and this requirement is vacuous.

Sequence 2 is feasible. Buying every nonempty offer supplies $\Delta$ neighbors to sets meeting $D$, respectively $a$ and $b$ neighbors to nonempty subsets of $A$ and $B$, and $a+b>c$ to subsets of $A\cup B$ meeting both. By~\eqref{eq:envelope-target}, $A$ itself must gain at least $a$ neighbors and $B$ at least $b$. Only their respective types can supply these neighbors, so every middle offer is indispensable.

Use the same random bits on common prefixes. Both purchase requirements hold almost surely on sequence 3 because they hold almost surely on the first two sequences. Before the final phase the cost is already at least $\Delta-c+a+b$. The last $\Delta$ offers alone attain the target, and fewer purchases cannot suffice. Maximizing $a+b-c$ proves the claim. The sequences use at most four nonempty capability types and are fixed before any random choices.

\end{proof}

\subsection{Illustrative initial pools}
\paragraph{Dedicated initial specialists.} With $r_0+1$ dedicated resources per task, $h_{\R_0}(Q)=r_0|Q|$ for nonempty $Q$. Thus $\bar p(Q)=\Delta$ for every nonempty $Q$. For $n\geq2$ this violates disjoint superadditivity. This class realizes the severe lower bounds in the preceding sections.

\paragraph{Fully flexible initial pools.} For $n+r_0$ universal initial resources, $\bar p(Q)=[|Q|-(n-\Delta)]_+$ when $\Delta\leq n$; the convex cardinality function is supermodular, recovering Theorem~\ref{thm:flexible}. For $\Delta>n$, $\bar p(Q)=\Delta-n+|Q|$ on nonempty $Q$, so any two disjoint nonempty sets violate superadditivity when $n\geq2$. The restriction $\Delta\leq n$ is therefore necessary for universal representability in this class (for $n=1$ all targets remain matroidal).

\paragraph{A heterogeneous example.} Let $\J=\{1,2,3\}$ and let the initial pool contain three universal resources and one specialist for task~3. Then $r_0=1$. For target $k=3$, $\Delta=2$, one verifies $\bar p(Q)=|Q\cap\{1,2\}|$, which is modular. Target attainment reduces to finding a matching of two distinct acquired candidates to tasks~1 and~2, and the online policy is optimal.

\paragraph{One-level improvement.} If $\Delta=1$, the envelope equals one exactly on sets containing at least one minimal tight Hall set. When there is one such set, the envelope is the indicator of its containment and is supermodular. When there are at least two, their disjointness (Theorem~\ref{thm:bottlenecks}) violates superadditivity. Thus for one-level improvement universal matroid representability holds precisely when $q=1$.

\section{How candidate capabilities affect acquisition cost}\label{sec:bounded-capabilities}
We now restrict arriving candidates, but not initial resources, to $|S_i|\leq d$ for an integer $d\geq1$. Throughout this section acquisition costs are one. We use the cost-competitive variant of Section~\ref{subsec:cost}, in which the policy must attain the target on every feasible instance, without being supplied a benchmark budget. We also state implications for known-budget augmentation separately.

\paragraph{Information about candidate capabilities.}
For the hard spending caps in~\eqref{eq:bounded-augmentation} and~\eqref{eq:rbg-aug}, the planner knows an upper bound $d$ before the first offer. The bound need not be attained. The uncapped TRG and RBG policies require no such input. Their cost bounds on feasible instances hold with $d=\max_{i\in U}|S_i|$ evaluated after the sequence ends. The optimal specialist policy in Section~\ref{subsec:specialists} uses the advance promise that every offer has at most one qualification.

\subsection{General capability-dependent guarantees}
\begin{theorem}[Bounded-capability acquisition]\label{thm:bounded-capability}
For an arbitrary operational initial pool and desired improvement $\Delta$, TRG using a minimum-weight representative set is a polynomial-time deterministic policy with
\begin{equation}\label{eq:bounded-capability}
 C_{\ALG}\leq\Phi_k(\R_0)\leq d\Delta C^*
\end{equation}
on every feasible instance, under arbitrary arrival order. Given a budget $B>0$ and a capability bound $d$, guaranteed target attainment is possible with hard augmentation
\begin{equation}\label{eq:bounded-augmentation}
 \beta\leq\max\{1,\min\{\Phi_k(\R_0)/B,d\Delta\}\}.
\end{equation}
\end{theorem}
\noindent\emph{Proof.} See Appendix~\ref{ec:thm:bounded-capability}.

For $\Delta=1$, this recovers the $d$-competitive bound of the one-level analysis. The next lower bound is for the unknown-benchmark cost-competitive variant, not a lower bound of $d$ for every fixed known budget.

\begin{theorem}[Capability-size lower bound]\label{thm:d-lower}
For any $d\geq1$ and $\Delta\geq1$, the worst-case cost-competitive ratio of any policy required to attain the target with certainty is at least $d$, even with known horizon and unit costs. This holds for deterministic policies and for randomized policies with almost-sure success and expected-cost guarantees against an oblivious adversary.
\end{theorem}
\noindent\emph{Proof.} See Appendix~\ref{ec:thm:d-lower}.

For known-budget augmentation, the guard-task construction in Theorem~\ref{thm:general-aug} with $n=d+1$ and $B=2\Delta$ uses only candidates of capability size at most $d$ (there are no universal final offers when $s=\Delta$). It gives the separate lower bound $\beta\geq(d+1)/2$ at this budget. Without a supplied budget, Theorems~\ref{thm:bounded-capability} and~\ref{thm:d-lower} match at $\Delta=1$. Sections~\ref{subsec:hierarchical-lower} and~\ref{subsec:recursive-blocks} establish the tight asymptotic dependence for arbitrary improvements.

\subsection{A limitation of target-aware rank greedy}
The dependence on $\Delta$ in the analysis of TRG cannot in general be removed just by sharpening its performance bound. Take a fully flexible initial pool with $n\geq\Delta$. Each minimum-weight representative set has $\Delta$ tasks (Section~\ref{subsec:flexible}); label the chosen representatives $1,\ldots,\Delta$. Give $\Delta-j+1$ specialists for task $j$ in consecutive groups $j=1,\ldots,\Delta$, with no other offers. All arriving candidates have capability size one.

For a specialist count vector $x$ in this initial pool, the task-wise margin is
\[
 \rho_j(\R_0\cup X)=r_0+x_j+\sum_{\ell\ne j}\min\{1,x_\ell\},
\]
obtained by minimizing $n+r_0-|Q|+x(Q)$ over $Q$ containing $j$. Before group $j$, exactly $j-1$ other tasks have positive counts, so every offer in that group increases the uncapped task-wise margin of $j$ by one until its deficit is exhausted. The target is not attained before the last group because the matching rank of the acquired specialists is the number of distinct covered tasks, by Theorem~\ref{thm:flexible}. Thus TRG purchases every offer. The offline solution selects one specialist per representative task, obtaining rank $\Delta$ at cost $\Delta$. The ratio is
\begin{equation}\label{eq:trg-gap}
 \frac{C_{\mathrm{TRG}}}{C^*}=\frac{\Delta(\Delta+1)/2}{\Delta}=\frac{\Delta+1}{2}.
\end{equation}
For any deterministic choice of minimizing representative set, this is a fixed adversarial sequence (the initial pool and the policy determine the chosen representatives). This is a limitation of TRG, not an impossibility for the underlying acquisition problem: the single-matroid algorithm is optimal for these fully flexible pools.

\subsection{Specialist-only candidates: a partition-closure reduction}\label{subsec:specialists}
We next show that $d=1$ admits an optimal online algorithm for every initial pool and every target, even when the universal condition of Theorem~\ref{thm:universal-matroid} fails. Empty-capability candidates can be ignored. Write $x_j$ for the number of acquired specialists for task $j$, and $x(Q)=\sum_{j\in Q}x_j$. The crucial difference from unrestricted capabilities is the equality $|N_X(Q)|=x(Q)$: a specialist never contributes to two disjoint task subsets.

Define the partition closure of the deficit $p$ from \eqref{eq:deficit-envelope} by
\begin{equation}\label{eq:partition-deficit}
 p^\oplus(Q)=\max_{\mathcal P}\sum_{P\in\mathcal P}p(P),
\end{equation}
where $\mathcal P$ ranges over subpartitions of $Q$ (collections of pairwise disjoint nonempty subsets of $Q$, including the empty collection). In particular, $p^\oplus(\varnothing)=0$. Additivity and nonnegativity of $x$ imply that the specialist target constraints are exactly
\begin{equation}\label{eq:partition-target}
 x(Q)\geq p^\oplus(Q),\qquad Q\subseteq\J.
\end{equation}
Indeed, the original constraints $x(P)\geq p(P)$ imply $x(Q)\geq\sum_{P\in\mathcal P}p(P)$ for each subpartition; conversely $p^\oplus\geq p$.

\begin{lemma}[Supermodular partition closure]\label{lem:partition}
The function $p^\oplus$ is normalized, integer-valued, nonnegative, monotone and supermodular.
\end{lemma}
\noindent\emph{Proof.} See Appendix~\ref{ec:lem:partition}.

The lemma is a classical upper Dilworth truncation, expressed using subpartitions so that nonpositive requirements may be omitted \cite{schrijver2003combinatorial}. We include its proof for the specific residual deficit and to make explicit why the disjointness and additivity of specialist contributions enable the online reduction; the truncation itself is not a new matroid-theoretic result.

\begin{theorem}[Optimal acquisition for specialist-only arrivals]\label{thm:specialist-opt}
Let $L=p^\oplus(\J)$. For a specialist-only candidate ground set $U$, the function
\begin{equation}\label{eq:specialist-rank}
 r_{\mathrm{sp}}(X)=L-\max_{Q\subseteq\J}\{p^\oplus(Q)-x_X(Q)\}
\end{equation}
is a matroid rank on $U$. A set attains the resilience target exactly when its rank equals $L$. There is a polynomial-time deterministic online policy which attains the target at cost $L=C^*$ on every feasible instance, under arbitrary arrival order, with at most $L$ purchases on infeasible instances.
\end{theorem}
\noindent\emph{Proof.} See Appendix~\ref{ec:thm:specialist-opt}.

The matroid can also be described by the integral polymatroid $b^\oplus(P)=L-p^\oplus(\J\setminus P)$: a set of nonempty specialists is independent exactly when $x(P)\leq b^\oplus(P)$ for every $P$. Empty offers are loops. Indeed, these inequalities are equivalent to $r_{\mathrm{sp}}(X)=|X|$ by complementing $Q$ in \eqref{eq:specialist-rank}. If a known feasible budget $B$ is supplied, the policy needs no augmentation: if $B<L$, no instance is feasible within $B$, so simply reject all offers; otherwise the policy uses at most $L\leq B$ on every execution.

\paragraph{Polynomial implementation.} Given the current specialist counts $x$, consider the residual linear program
\begin{equation}\label{eq:specialist-residual}
 \begin{aligned}
 L_{\rm rem}(x)=\min_{y\geq0}\quad &\sum_{j\in\J} y_j\\
 \text{subject to}\quad &x(Q)+y(Q)\geq p(Q),\qquad Q\subseteq\J.
 \end{aligned}
\end{equation}
The variable $y_j$ counts additional hypothetical specialists of type $j$; real future offers need not have these multiplicities. We show that the LP has an integer optimum and value
\begin{equation}\label{eq:residual-value}
 L_{\rm rem}(x)=\max_{Q\subseteq\J}\{p^\oplus(Q)-x(Q)\}.
\end{equation}
By nonnegativity of $x,y$, the constraints in \eqref{eq:specialist-residual} are equivalent to $y(Q)\geq q(Q):=p^\oplus(Q)-x(Q)$ for all $Q$. The function $q$ is normalized and supermodular but need not be monotone or nonnegative. Its monotone envelope $q^+(P)=\max_{Q\subseteq P}q(Q)$ is normalized, monotone and supermodular: for maximizers $A\subseteq P,B\subseteq Q$, supermodularity of $q$ implies $q(A)+q(B)\leq q^+(P\cup Q)+q^+(P\cap Q)$. Because $y\geq0$, the constraints are also equivalent to $y(P)\geq q^+(P)$. They imply $y(\J)\geq q^+(\J)$. For any ordering $j_1,\ldots,j_n$ of the tasks, put $P_\ell=\{j_1,\ldots,j_\ell\}$ and $y_{j_\ell}=q^+(P_\ell)-q^+(P_{\ell-1})$. These integers are nonnegative. Increasing marginal gains of a supermodular function give $y(Q)\geq q^+(Q)$ by summing over the elements of $Q$ in that order. Thus this vector is feasible with total $q^+(\J)$, proving \eqref{eq:residual-value} and integrality.

For a rational nonnegative vector $y$, a separation oracle for \eqref{eq:specialist-residual} checks the minimum of
\[
 |N_{\R_0}(Q)|-|Q|+x(Q)+y(Q)
\]
over nonempty $Q$, and tests whether it is at least $k$. To implement this by forced cuts, use the network of Proposition~\ref{prop:mincut} with source-to-task capacity one, task-to-resource arcs of sufficiently large capacity, and unit resource-to-sink arcs. Add a task-to-sink arc of capacity $x_j+y_j$ for each task $j$. A finite cut with source-side tasks $Q$ has minimum capacity $n+h_{\R_0}(Q)+x(Q)+y(Q)$. Force each task onto the source side in turn and take the minimum. The large capacities may be chosen larger than the sum of finite capacities plus one. The constraints with $p(Q)=0$ are automatic for nonnegative counts. Thus separation is polynomial. The LP has a feasible solution $y_j=\Delta$ and can be restricted to the box $0\leq y_j\leq n\Delta$ without changing its optimal value. Polynomial-time linear optimization from separation \cite{schrijver2003combinatorial} therefore evaluates \eqref{eq:specialist-residual} with polynomial bit complexity. In particular $L=L_{\rm rem}(0)$ and $r_{\mathrm{sp}}(X)=L-L_{\rm rem}(x_X)$. Buy an arriving specialist exactly when it strictly decreases the minimum number of additional hypothetical specialists needed to attain the target. This proves the computational claim of Theorem~\ref{thm:specialist-opt} without enumerating subpartitions.

\paragraph{Why a rejected specialist stays dispensable.}
Let $f(x)=L_{\rm rem}(x)$. If adding a specialist for $j$ leaves $f$ unchanged, some maximizing set $A$ in~\eqref{eq:residual-value} excludes $j$, since every term containing $j$ dropped by one. For later counts $y\ge x$ choose any maximizer $B$ at $y$. Supermodularity and $(y-x)(B\setminus A)\ge0$ imply
\[
 (p^\oplus-x)(A)+(p^\oplus-y)(B)
 \le (p^\oplus-x)(A\cup B)+(p^\oplus-y)(A\cap B).
\]
The two terms on the right must therefore attain their respective maxima. Since $A\cap B$ excludes $j$, the same offer still leaves $f(y)$ unchanged. This argument relies on the specialist promise.

\paragraph{Examples and comparison.} For $r_0+1$ dedicated initial resources per task, $p^\oplus(\J)=n\Delta$. For a fully flexible initial pool of $n+r_0$ universal resources, $p^\oplus(\J)=\Delta$ when $\Delta\leq n$: at most one positive part is necessary to maximize the sum since $p(Q)=[|Q|-(n-\Delta)]_+$. More directly, any subpartition of $m\geq1$ positive parts has total deficit at most $n-m(n-\Delta)\leq\Delta$, and $p(\J)=\Delta$. When $\Delta>n$, every nonempty part has deficit $\Delta-n+|Q|$, so the singleton partition maximizes the sum and $L=n(\Delta-n+1)$. Thus specialist-only acquisition remains matroidal beyond the threshold at which unrestricted acquisition ceases to be universally matroidal. In general $\Delta\leq L\leq n\Delta$.

\subsection{Hierarchical lower bounds}\label{subsec:hierarchical-lower}
Two variants of one construction distinguish the cost of guaranteed attainment from the multiplier needed when a budget is supplied. Write $H=\lfloor\log_2\Delta\rfloor$ and $h=2^H$. Let $M(s)$ be the sum of smaller child leaf counts at the internal nodes of a binary tree with $s$ leaves split recursively into halves rounded down and up.

\begin{theorem}[Hierarchical lower bounds]\label{thm:hierarchical-lower}
For $d\ge2$ and every integer $\Delta\ge1$, the worst-case expected cost ratio of every policy guaranteeing almost-sure attainment without a supplied budget is at least
\begin{equation}\label{eq:hierarchical-lower}
 d\rho(\Delta)=d\left(1+\frac H2+\frac{\Delta-h}{2h}\right).
\end{equation}
This holds for every prescribed initial resilience, even with known horizon and an oblivious adversary. For the separate supplied-budget model with $B=\Delta$ and failure probability at most $\delta<1$, the hard multiplier satisfies
\begin{equation}\label{eq:hierarchical-aug}
 \beta\ge\max\{1,(1-\delta)(1+M(\Delta)/\Delta)\}.
\end{equation}
\end{theorem}

\paragraph{Two choices of tree.}
Start with $r_0=0$ and $k=\Delta$. For the cost ratio use $m=2h$ leaves. For the supplied budget use $m=\Delta$ leaves. In both cases put $e=m-\Delta$. The first choice keeps all splits balanced. The second ensures that the forcing continuations admit solutions within the supplied budget.

Use a rooted tree with $m$ leaves. A node $v$ with $m_v>1$ leaves splits into children with $\lfloor m_v/2\rfloor$ and $\lceil m_v/2\rceil$ leaves. Each leaf carries a primary task. Put $a_v=\lfloor m_v/2\rfloor$. Each internal node carries $a_v$ satellite tasks except the root, which carries $a_v-e$ (nonnegative since $m\le2\Delta$). Write $\mathcal L,\mathcal S$ for the primary and satellite tasks, $\J_v$ for the subtree tasks and $s_v=|\J_v\cap\mathcal S|$. Thus $|\mathcal S|=M(m)-e$.
Create $\Delta-a_{\rm root}$ initial resources at the root and $a_{\mathrm{parent}(v)}-a_v$ fresh resources at each nonroot node. Let $P_v$ collect all resources on the path to $v$ including its endpoints, so $|P_v|=\Delta-a_v$. A primary task at leaf $\ell$ sees $P_\ell$. A satellite at $v$ sees the union $D_v$ of the leaf neighborhoods below $v$. For children $u,w$ of $v$, $D_u\cap D_w=P_v$. Induction from the leaves therefore gives
\begin{equation}\label{neigh}
 |N_{\R_0}(\J_v)|=|D_v|=\Delta+s_v+e_v,\qquad
 e_v=\begin{cases}e&v\text{ is the root},\\0&\text{otherwise}.\end{cases}
\end{equation}
Indeed, the two child sizes sum to $2\Delta+s_u+s_w$ and their overlap has size $\Delta-a_v$. At an internal root the correction arises because only $a_v-e$ satellites were retained there. The deficit of $\J_v$ is $m_v-e_v$.

\paragraph{Slack for arbitrary subsets.}
For nonempty $Q\subseteq\J_v$ put
\[
 \lambda_v(Q)=|N_{\R_0}(Q)|-\Delta-|Q\cap\mathcal S|.
\]
This is the surplus after buying one specialist per primary task. At a leaf it is zero. If $Q$ contains a satellite at $v$, it equals $s_v+e_v-|Q\cap\mathcal S|$. Otherwise it is inherited when $Q$ lies in one child. When $Q$ meets both children without a satellite at $v$, the two neighborhoods intersect in $P_v$, giving
\begin{equation}\label{slack}
 \lambda_v(Q)=\lambda_u(Q\cap\J_u)+\lambda_w(Q\cap\J_w)+a_v.
\end{equation}
Induction gives $\lambda_v(Q)\ge0$ in all cases.

\begin{lemma}[Ancestor monotonicity]\label{ancestor}
Fix a task set $Q$ and write $Q_v=Q\cap\J_v$. If $Q_v\ne\varnothing$ and $x$ is an ancestor of $v$, then $\lambda_x(Q_x)\ge\lambda_v(Q_v)$.
\end{lemma}
\begin{proof}
It suffices to take $x$ to be the parent. If $Q_x$ lies in $\J_v$, the two slacks coincide. If $Q_x$ meets both children without a satellite at $x$, apply~\eqref{slack} and nonnegativity of the other child's slack. If $Q_x$ contains a satellite at $x$, then
\[
 \lambda_x(Q_x)=s_x+e_x-|Q_x\cap\mathcal S|
 \ge s_v-|Q_v\cap\mathcal S|\ge\lambda_v(Q_v).
\]
Every omitted satellite below $v$ is also omitted below $x$, and $e_x\ge0$ even at the root. The last inequality uses $N_{\R_0}(Q_v)\subseteq D_v$ in~\eqref{neigh} and $e_v=0$ for a nonroot. Iterating proves the claim.
\end{proof}

Write $\lambda$ for root slack. The initial margin is $\Delta+\lambda(Q)-|Q\cap\mathcal L|$. For $m=\Delta$ it is nonnegative immediately. For $m=2h$, a set inside one child contains at most $h$ primaries. Any other set has slack at least $e$ by the root satellite formula or~\eqref{slack} with $a_{\rm root}=h\ge e$. Thus the pool is operational. Its full-set margin is zero by~\eqref{neigh}. Buying all primary specialists attains the target by nonnegative slack. Among specialist offers each primary needs its own purchase because its initial neighborhood has size $\Delta$.
\paragraph{Feasible continuations that force purchases}
Offer one specialist for each satellite, grouping by node with parents before descendants. Then offer one specialist for each primary. Fix the decision on the $j$th satellite of node $v$, including this offer in the common prefix. Let $W$ be the $j$ satellites seen at $v$. In the alternative continuation, pair
\[
 p=j+e_v\le a_v
\]
distinct leaves from one child with as many distinct leaves from the other. Offer a single resource eligible for both tasks of each pair and one specialist per unpaired primary in the tree. No further satellites appear. The extra $e$ pairs at the root compensate for the missing satellites.

\begin{lemma}\label{force}
Buying the specialists of $W$ and all the alternative suffix offers suffices. Omitting the current specialist makes the alternative infeasible even with every other offer.
\end{lemma}
\begin{proof}
For a task set $Q$ let $c(Q)$ count pairs contained in $Q$. Relative to buying every primary specialist the new neighborhood loses $c(Q)$ and gains $|Q\cap W|$. We need $\lambda(Q)+|Q\cap W|\ge c(Q)$. If $c(Q)>0$, the restriction $Q_v=Q\cap\J_v$ meets both children. Without a satellite at $v$, its slack is at least $a_v\ge p$ by~\eqref{slack}. With one, its slack counts omitted satellites plus $e_v$, hence is at least $j-|Q\cap W|+e_v$. In each case Lemma~\ref{ancestor} proves the inequality. For $c(Q)=0$ it holds immediately.

No previous descendant offer exists. Exactly $j$ prefix offers and $m_v-p$ suffix offers meet $\J_v$. Their sum is $m_v-e_v$, precisely its deficit. Rejecting the current offer leaves this constraint unsatisfied.
\end{proof}

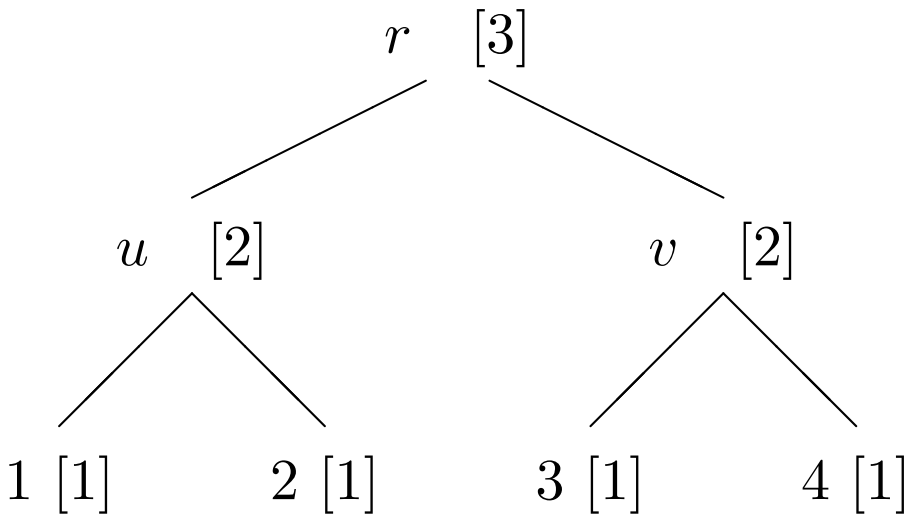
\begin{figure}[htb]
\centering
\begin{minipage}[c]{.48\linewidth}
\centering
\setlength{\unitlength}{1pt}
\begin{picture}(200,115)
\put(100,102){\makebox(0,0){$r\quad[3]$}}
\put(94,94){\line(-2,-1){44}}
\put(106,94){\line(2,-1){44}}
\put(50,62){\makebox(0,0){$u\quad[2]$}}
\put(150,62){\makebox(0,0){$v\quad[2]$}}
\put(50,54){\line(-1,-1){25}}
\put(50,54){\line(1,-1){25}}
\put(150,54){\line(-1,-1){25}}
\put(150,54){\line(1,-1){25}}
\put(25,18){\makebox(0,0){$1\ [1]$}}
\put(75,18){\makebox(0,0){$2\ [1]$}}
\put(125,18){\makebox(0,0){$3\ [1]$}}
\put(175,18){\makebox(0,0){$4\ [1]$}}
\end{picture}
\end{minipage}\hfill
\begin{minipage}[c]{.51\linewidth}
\centering\small
\begin{tabular}{@{}ll@{}}
\toprule
Prefix & Forcing suffix\\
\midrule
$r$ & $\{1,3\},\{2,4\}$\\
$r,u$ & $\{1,2\},\{3\},\{4\}$\\
$r,u,v$ & $\{3,4\},\{1\},\{2\}$\\
\midrule
$r,u,v$ & Actual suffix\\
 & $\{1\},\{2\},\{3\},\{4\}$\\
\bottomrule
\end{tabular}
\end{minipage}
\caption{One copy at $\Delta=3$. Each node shows its task and the initial deficit of its entire subtree in brackets. Each prefix lists satellite specialists. In each of the first three rows the last specialist seen is indispensable for the indicated continuation. Empty padding is omitted.}
\label{example}
\end{figure}
\paragraph{The first nonpower of two.}
Figure~\ref{example} illustrates $\Delta=3$ and $m=4$. The four leaf neighborhoods can be written as
$\{a,b,c\},\{a,b,d\},\{a,f,g\},\{a,f,i\}$.
There is one satellite at each internal node. After the root specialist appears, the forcing suffix offers two pairs across the split, for example $\{1,3\}$ and $\{2,4\}$. These two offers and the root specialist cover the full deficit of three. On the actual sequence the two child specialists are forced in turn, and the four primary specialists are indispensable. This gives seven purchases against four. The split accounting charges three at the root, two for the smaller child at the first split and one for each subsequent split. Thus the same total arises from the upper and lower bounds, with different contributions at individual levels. Using just one pair at the root would leave three primary offers in the suffix and would fail to force the root purchase by the full-set constraint.

\begin{proof}[Proof of Theorem~\ref{thm:hierarchical-lower}]
\emph{Supplied budget.} Set $m=\Delta$ and use one copy. The main sequence and each alternative have horizon $m+|\mathcal S|$ after padding with empty offers. The alternative of Lemma~\ref{force} buys $j$ satellites and $m-j$ primary-task offers, since $e=0$. Thus every sequence is eligible under $B=\Delta$, with optimum exactly $\Delta$ by the full-set constraint. The probability of buying each forced satellite is at least $1-\delta$ on its alternative and hence on the common prefix of the main sequence. Each primary specialist is necessary on the main sequence. Consequently $\beta\Delta\ge\mathbb E[C_T]\ge(1-\delta)(\Delta+M(\Delta))$. A successful run also requires at least $\Delta$ purchases. At depth $i<H$ all $2^i$ nodes are internal and contribute at least $(\Delta-2^i)/2$ satellites in total. Hence $M(\Delta)\ge(\Delta H-2^H+1)/2$.

\emph{No supplied budget.} Set $m=2h$. The root carries $\Delta-h$ satellites and each of the $H$ remaining internal levels carries $m/2$. Thus $|\mathcal S|=\Delta-h+mH/2$.
Take $d$ disjoint copies. Offer all satellite specialists first, observing the tree order within each copy, then all primary specialists. Finally offer $m$ resources, one for each leaf position, eligible for that position in all $d$ copies. Set the common horizon to $d(m+|\mathcal S|)+m$. Complete every shorter continuation with empty offers.

To check a shared purchase set $X$, restrict a nonempty $Q$ to the copies as $Q_i$, and choose any $j$ with $Q_j\ne\varnothing$. Initial resources are disjoint across copies. Thus, if each copy meets the target,
\[
 h_{\R_0\cup X}(Q)=\sum_i h_{\R_0}(Q_i)+|N_X(Q)|
 \ge h_{\R_0}(Q_j)+|N_X(Q_j)|\ge\Delta.
\]
We used nonnegative initial margins and counted new neighbors from just one copy, so no shared resource is counted twice. The last $m$ offers alone therefore suffice. Each primary singleton needs a new neighbor and any offer serves at most $d$ of the $dm$ primaries, so $C^*=m$.

At a satellite decision use Lemma~\ref{force} in its copy and offer primary specialists for all other copies. This fits the horizon, is feasible, and preserves the witness $\J_v$. At a primary decision finish the primary phase and omit all shared offers. Its singleton forces the purchase. Each alternative is a fixed sequence with the same prefix through the decision, so almost-sure success forces purchase with probability one on the main sequence. There are only finitely many such decisions. Consequently
\[
 \frac{\mathbb E[C_T]}{C^*}\ge
 \frac{d(m+|\mathcal S|)}m
 =d\left(1+\frac H2+\frac{\Delta-h}{2h}\right).
\]
Adding $r_0$ universal initial resources and increasing the target by $r_0$ preserves every deficit. This completes the lower bound for $d\ge2$. Crucially, the forcing suffixes may use two-task offers even when all offers seen so far are specialists.
The number of tasks used is $d(m+|\mathcal S|)=d(\Delta+h(H+1))$. At powers of two the root also has no initial resources, so the two child trees are disjoint. We exploit this in Section~\ref{extensions}.
The same shift by universal initial resources applies in the supplied-budget construction. The multiple-copy witnesses need not be feasible at cost $\Delta$, which is why they are used only without a supplied budget.
\end{proof}

\subsection{Recursive maximum-deficit blocks: a sharp upper bound}\label{subsec:recursive-blocks}
We now give an online policy with a matching guarantee for every increment. The key is a dynamic decomposition of the residual Hall deficits that permanently removes redundant cross-block constraints. Throughout this subsection let $A\supseteq\R_0$ be an operational pool, and define $p_A(\varnothing)=0$ and $p_A(Q)=[k-h_A(Q)]_+$ for $Q\ne\varnothing$. Thus $0\leq p_A(Q)\leq\Delta$. The initial function $p_{\R_0}$ is the function $p$ of \eqref{eq:deficit-envelope}.

\par\medskip\noindent\textbf{Why a scalar potential is insufficient.}\enspace Let $L_k(A)$ denote the minimum number of hypothetical specialists needed to reach $k$ from $A$ (the partition-closure value of the residual deficit, as in Section~\ref{subsec:specialists}). It vanishes exactly when the target holds, and $L_k(\R_0)\leq d C^*$ on feasible instances, by replacing each offline-selected candidate with a specialist for each of its capabilities. However, buying only candidates that strictly reduce $L_k(A)$ is not safe. For three tasks, take the initial capability sets $\{1,3\},\{1,2,3\},\{2,3\}$, so $r_0=0$, and target $k=2$. Offer first $a$ with $S_a=\{3\}$, then $b$ with $S_b=\{1,2\}$. The specialist-completion values of the initial, $a$-augmented, $b$-augmented and doubly augmented pools are $2,2,1,0$, respectively. Indeed, initially tasks 1 and 2 each require one additional compatible resource, and these two specialists suffice; adding $a$ does not eliminate either singleton deficit. After adding $b$, the only positive deficit is that of the full task set, equal to one, and $a$ eliminates it. Rejecting $a$ therefore loses feasibility. This also shows that the reduction in $L_k(A)$ is not generally a submodular progress function on arriving resources.

\begin{lemma}[Permanent domination by a maximum-deficit block]\label{lem:permanent-domination}
For any task domain $D\subseteq\J$, let $B\subseteq D$ attain the maximum positive deficit $p_A(B)=\max_{Q\subseteq D}p_A(Q)>0$. For every $Q\subseteq D$ with $Q\cap B\ne\varnothing$, and every future resource set $Y$ disjoint from $A$,
\begin{equation}\label{eq:permanent-domination}
 p_{A\cup Y}(Q\cap B)\geq p_{A\cup Y}(Q).
\end{equation}
\end{lemma}
\begin{proof}
Write $a_A(Q)=k-h_A(Q)$ on nonempty sets. This function is supermodular on intersecting nonempty sets, since $h_A$ is submodular. For $Q$ intersecting $B$, both the union and intersection are nonempty, and $a_A(Q\cup B)\leq a_A(B)$ by the maximum-deficit property. Hence $a_A(Q\cap B)\geq a_A(Q)+a_A(B)-a_A(Q\cup B)\geq a_A(Q)$, and taking positive parts gives the desired inequality at $Y=\varnothing$. For nonempty $P$, $p_{A\cup Y}(P)=[p_A(P)-|N_Y(P)|]_+$. Since $N_Y(Q\cap B)\subseteq N_Y(Q)$, the inequality persists for every $Y$.
\end{proof}

\par\medskip\noindent\textbf{Decomposition.}\enspace Define $\mathsf{Decompose}(A,D)$ as follows. In the remaining domain, choose an inclusion-minimal subset attaining the maximum positive deficit; output it as a block and delete its tasks from the domain. Repeat until the remaining domain has no positive deficit. An empty domain gives no blocks. Ties may be broken deterministically. The output blocks are pairwise disjoint. Every block $B$ has a positive label $\ell=p_A(B)$, and $p_A(P)<\ell$ for every proper subset $P\subsetneq B$. By Lemma~\ref{lem:permanent-domination}, for every $Q\subseteq D$ with positive deficit, the first output block meeting $Q$ contains a nonempty subset $P=Q\cap B$ with $p_A(P)\geq p_A(Q)$. Such a block exists: otherwise $Q$ lies in the zero-deficit remainder. Moreover, the dominance persists after all future acquisitions. Consequently, the target constraints within $D$ are permanently equivalent to the constraints restricted to the output blocks, including all subsets within each block. This equivalence concerns terminal feasibility, not merely the maximum deficit at the moment of decomposition.

\begin{quote}
\textbf{Recursive bottleneck greedy (RBG).} Initialize $A=\R_0$ and the active block collection $\mathcal B=\mathsf{Decompose}(A,\J)$. On arrival of resource $i$ with capability set $S_i$:
\begin{enumerate}[leftmargin=*,nosep]
 \item If $S_i$ intersects no active block, reject $i$.
 \item Otherwise acquire $i$, update $A\leftarrow A\cup\{i\}$, and replace each intersected block $B$ by $\mathsf{Decompose}(A,B)$. Keep all nonintersected blocks unchanged.
\end{enumerate}
If $\mathcal B$ is empty, reject all remaining candidates. No budget or optimum cost is used by this policy.
\end{quote}

We first establish which offers may be rejected. We then count the refinements triggered by accepted offers and bound their cost by charging a fixed specialist completion. Finally, we give an implementation using the smallest source sides of minimum cuts.

\begin{theorem}[Preservation of feasible continuations]\label{thm:preserve}
For every sequence, every prefix $P_t$ with purchases $X_t$ under uncapped RBG, and every finite collection $Y$ of resources disjoint from $\R_0\cup P_t$,
\[
 \res(\R_0\cup X_t\cup Y)\ge k
 \quad\Longleftrightarrow\quad
 \res(\R_0\cup P_t\cup Y)\ge k.
\]
In particular, RBG succeeds whenever the complete sequence permits attainment.
\end{theorem}
\begin{proof}
At initialization, and after each refinement, the active blocks are disjoint. Every positive deficit constraint on $\J$ is dominated by a constraint contained in some active block, and this dominance remains valid after arbitrary future acquisitions. This holds initially by decomposition. If a block is refined, transitivity of domination gives the invariant: a subset of the old block is either satisfied in the updated pool, or dominated by a subset of a child. Constraints already satisfied remain satisfied. An unhit block has unchanged deficits, and every old dominance inequality persists under the new acquisition by the same neighborhood-inclusion argument as in Lemma~\ref{lem:permanent-domination}. In particular, for any future set $Y$, the pool $A\cup Y$ attains the target exactly when all Hall constraints contained in the current active blocks are satisfied.

If a candidate is rejected, it has no neighbor in any active block and cannot affect any such constraint, even after arbitrary further acquisitions. Hence, for every common future set $Y$, $A\cup Y$ attains the target if and only if $A\cup\{i\}\cup Y$ does. By induction over arrivals, the selected prefix and complete prefix have the same target attainability after any common future collection (apply the previous equivalence with the current candidate included in the continuation, and then the rejection equivalence if it is rejected). At the final horizon, feasibility of the full candidate pool therefore implies success. All statements refer to the uncapped RBG policy.
\end{proof}

\paragraph{Following a split at $\Delta=4$.}
Take one tree from Theorem~\ref{thm:hierarchical-lower} with four primary tasks $1,2,3,4$. Denote the two root satellites by $r,s$ and the two child satellites by $u,v$. The eight initial resources are labelled $a,\ldots,h$. The primary neighborhoods, in order, are
\[
 \{a,b,c,d\},\quad\{a,b,c,e\},\quad
 \{a,b,f,g\},\quad\{a,b,f,h\}.
\]
Each child satellite sees the union of the two corresponding primary neighborhoods. Each root satellite sees all eight resources. Set $D_1=\{1,2,u\}$ and $D_2=\{3,4,v\}$. The entries below give each active block followed by its deficit in parentheses. Write $[j]$ for the singleton $\{j\}$ in this table.
\begin{center}
\small
\begin{tabular}{@{}llc@{}}
\toprule
Specialist just offered & Active blocks after processing & Purchases\\
\midrule
Initial state & $\J\ (4)$ & 0\\
$r$ & $\J\setminus\{r\}\ (3)$ & 1\\
$s$ & $D_1\ (2),\ D_2\ (2)$ & 2\\
$u$ & $[1]\ (1),\ [2]\ (1),\ D_2\ (2)$ & 3\\
$v$ & $[1]\ (1),\ [2]\ (1),\ [3]\ (1),\ [4]\ (1)$ & 4\\
$1,2,3,4$ in succession & One singleton disappears per offer & 8\\
\bottomrule
\end{tabular}
\end{center}
The offline planner buys only the four primary specialists. RBG spends eight, exactly $(1+\tfrac12\log_2 4)L$ since $L=4$. This trace illustrates one tree. The factor $d$ in the competitive lower bound requires the additional cross-copy offers of Theorem~\ref{thm:hierarchical-lower}. Although the observed sequence uses only specialists, the planner has no advance specialist-only promise.

\begin{theorem}[Cost of recursive bottleneck greedy]\label{thm:rbg}
Let $L=p^\oplus(\J)=L_k(\R_0)$ be the minimum number of hypothetical specialist acquisitions needed to reach the target from the initial pool. On every instance, including infeasible ones, the acquisition count of uncapped RBG satisfies
\begin{equation}\label{eq:rbg-structural}
 C_{\mathrm{RBG}}\leq c_\Delta L,\qquad c_\Delta=\rho(\Delta).
\end{equation}
On feasible instances with candidate capability size at most $d$,
\begin{equation}\label{eq:rbg-ratio}
 C_{\mathrm{RBG}}\leq c_\Delta d C^*.
\end{equation}
The guarantee holds for arbitrary arrival order and does not require a supplied budget or the horizon. For $\Delta=1$, RBG coincides with bottleneck-aware acquisition and satisfies $C_{\mathrm{RBG}}\leq L$.
\end{theorem}
\begin{proof}
Write $C=C_{\mathrm{RBG}}$. Fix a minimum hypothetical specialist completion of $\R_0$. Give a task set $B$ mass $w(B)$ equal to the number of these specialists assigned to its tasks, counting multiplicities. Every deficit of $B$ is at most
\[
 p_{\R_0}(B)\le t(w(B)),\qquad t(w)=\min\{w,\Delta\}.
\]
Indeed the specialists must supply all missing neighbors. Replacing each purchase of an offline optimum by one specialist per qualification never decreases the number of added neighbors of any set. Thus $L\le dC^*$ whenever feasible.

\paragraph{From purchases to a forest.}
Record each block as a node $v$ with creation label $\ell_v$ equal to its deficit. A hit processes it and produces its children, including a single child if the block remains unchanged as a set. Untouched blocks retain all their internal deficits. The parent deficit decreases by one, and every proper subset already had strictly smaller deficit by minimality. Thus the maximum child label is exactly $\ell_v-1$, taking an empty maximum as zero. Unprocessed nodes at the horizon have positive label and no children.

Let $\mathcal P$ be the processed nodes, and let $\mu_v$ denote the maximum child label, or zero if there are no children. Write $w_v$ for the block mass. At every node with children, designate one child of maximum mass as heavy and all others as light. Let $U$ consist of the roots and light nodes. Then
\begin{equation}\label{forest}
\begin{aligned}
 C &\le |\mathcal P|=\sum_{v\in\mathcal P}(\ell_v-\mu_v)
 \le\sum_v(\ell_v-\mu_v)\\
 &\le\sum_{v\in U}\ell_v\le\sum_{v\in U}t(w_v).
\end{aligned}
\end{equation}
A purchase may hit several blocks, but it processes at least one. Each processed node contributes exactly one, including when a single child retains the same task set. Adding unfinished leaves contributes their positive labels. Finally, $\mu_v$ is at least the label of the heavy child, even if another child has larger label. Subtracting just the heavy child's label at each parent cancels every heavy node exactly once. Child masses are positive integers with sum at most the parent mass, and the root masses sum to at most $L$.

\paragraph{Binary accounting.}
Represent each subtree by a binary tree of unit leaves with the same total mass as its root. At an internal node merge the child trees in decreasing order of mass, starting with the heavy child. Every incoming child after the first is the smaller side of its merge, so charging $t$ of that side pays its light term. Append unused units of parent mass one by one. For a terminal node simply merge its units. These extra merges only increase the bound. Consequently the charge per root is bounded by
\[
 \mathcal C(\mathcal T)=t(w)+\sum_{v\ {\rm internal}}t(\min\{a_v,b_v\}),
\]
where $w$ is the number of leaves and $a_v,b_v$ are child leaf counts. Lemma~\ref{cap} below bounds this by $\rho(\Delta)w$. Summing over roots proves the theorem.
\end{proof}

\subsubsection{A sharp bound for capped splits}
Let $\Sigma_2(w)$ be the total number of ones in the binary expansions of $0,\ldots,w-1$, with $\Sigma_2(0)=0$. We use Graham's digit-sum inequality~\cite{allouche},
\begin{equation}\label{graham}
 \Sigma_2(a+b)\ge \Sigma_2(a)+\Sigma_2(b)+\min\{a,b\}.
\end{equation}
Thus the sum of smaller child sizes over a binary tree is at most $\Sigma_2(w)$ by telescoping. Splitting as evenly as possible attains equality. Appendix~\ref{digits} gives the short parity proof.

\begin{lemma}\label{interp}
For every positive integer $w$, $\Sigma_2(w)\le w(\rho(w)-1)$.
\end{lemma}
\begin{proof}
First $\Sigma_2(x)\le (x/2)\log_2 x$ for integers $x\ge1$. To see this, split into halves rounded down and up, using equality in~\eqref{graham}. In the induction step on $x\ge2$, the difference between the logarithmic bound for the parent and the sum of the bounds for its children is $xH_2(z)/2$, where $z=\lfloor x/2\rfloor/x$ and $H_2$ is binary entropy. Concavity between $0$ and $1/2$ gives $H_2(z)\ge2z$, paying the smaller side. The base case is $\Sigma_2(1)=0$.

Now put $h=2^{\lfloor\log_2 w\rfloor}$ and $x=w-h$. Counting the leading bit above $h-1$ gives
\[
 \Sigma_2(w)=\tfrac h2\log_2 h+x+\Sigma_2(x).
\]
For $x=0$ this is exact at the claimed bound. Otherwise $\log_2(x/h)\le x/h-1$ since $\log_2 u-u+1$ increases to zero on $(0,1]$. Hence
\[
 \Sigma_2(w)\le \tfrac w2\log_2 h+x+\tfrac x2(x/h-1)
 =\tfrac w2\log_2 h+\tfrac{wx}{2h}=w(\rho(w)-1).
\]
\end{proof}

\begin{lemma}[Capped split bound]\label{cap}
Every binary tree with $w$ unit leaves satisfies $\mathcal C(\mathcal T)\le\rho(\Delta)w$. Equality holds for the complete binary tree with $2^{1+\lfloor\log_2\Delta\rfloor}$ leaves.
\end{lemma}
\begin{proof}
Induct on $w$. If the larger root child has mass $a\ge\Delta$ and the other has mass $b$, then the parent root charge equals $t(a)$ and the split pays $t(b)$. Thus the cost is exactly the sum of the two subtree costs, and induction applies.

Otherwise $w\le2\Delta$, including the one-leaf case. Dropping caps on internal charges gives $\mathcal C(\mathcal T)\le t(w)+\Sigma_2(w)$. For $w\le\Delta$ use Lemma~\ref{interp} and monotonicity of $\rho$. For $\Delta\le w\le2\Delta$ it suffices to show
\[
 F(w):=w\bigl(\rho(w)-\rho(\Delta)\bigr)-(w-\Delta)\le0.
\]
Put $h=2^{\lfloor\log_2\Delta\rfloor}$. On $[\Delta,2h]$ and $[2h,2\Delta]$ the function $F$ is convex because $\rho$ is affine with positive slope on each interval. At $\Delta$ the value is zero. At $2h$ it is zero because the slope of $\rho$ on $[h,2h]$ is $1/(2h)$. At $2\Delta$ it is zero because $\rho(2\Delta)=\rho(\Delta)+1/2$. This proves the inequality throughout.

At $w=2h$ a complete tree has all smaller child sizes at most $h\le\Delta$. Its cost is exactly $\Delta+\Sigma_2(2h)=2h\rho(\Delta)$.
\end{proof}

\subsubsection{Implementation and competitive guarantees}
\begin{proposition}[Flow complexity of RBG]\label{prop:flows}
Initialization and each individual arrival require at most $n(n+1)/2$ maximum-flow computations each. A rejected offer requires none. At time $t$, each network has at most $n+|A_t|+2$ vertices and $O(n|A_t|+n+|A_t|)$ arcs, where $A_t=\R_0\cup X_t$.
\end{proposition}
\begin{proof}
For a remaining domain $D$ of size $s>0$, run the forced cut of Proposition~\ref{prop:mincut} once for each $j\in D$, retaining every resource but restricting the tasks to $D$. These $s$ flows give the minimum nonempty Hall margin on $D$. Stop if this minimum is at least $k$. Otherwise the minimum-margin sets maximize the positive deficit. For every forcing task attaining the minimum, take the tasks on the smallest source side, obtainable by residual reachability. Choose a returned set of minimum cardinality. It is an inclusion-minimal maximizer because a strictly smaller maximizing subset would induce a returned set no larger than that subset by forcing any of its tasks. This implements a deterministic tie rule after fixing an order among equal sizes.

Each extraction reduces the domain size by at least one. Including a possible final unsuccessful search, a decomposition on $s$ tasks thus uses at most $s(s+1)/2$ flows. A purchase refines disjoint blocks of sizes $s_1,\ldots,s_r$, with $\sum_i s_i\le n$. Consequently
\[
 \sum_i s_i(s_i+1)/2\le n(n+1)/2.
\]
The network sizes follow from Proposition~\ref{prop:mincut}. With $V=n+|A_t|+2$ and $E=n|A_t|+n+|A_t|$, a per-arrival bound is $O(n^2(\mathsf{MF}(V,E)+V+E))$ elementary operations, where $\mathsf{MF}$ bounds a maximum flow. This includes building networks, residual searches and comparing candidate blocks by size. Only comparisons of margins with $k$ require the target's encoding, adding at most $O(n^2\log(k+2))$ bit operations for reading its bits across these comparisons. For polynomial bit complexity one may use integral forcing capacity $V$ and a polynomial-time flow algorithm.

The flow count depends on neither $\Delta$ nor $T$. Network size depends on the purchases so far. By Theorem~\ref{thm:rbg},
\[
 |A_t|\le|\R_0|+\min\{t,c_\Delta L\}.
\]
The algorithm needs none of $T,d,L$ as inputs.
\end{proof}

\begin{corollary}[Sharp bounds for bounded capabilities]\label{cor:tight-capability}
Let $\gamma^*(d,\Delta)$ be the optimal worst-case unit-cost competitive ratio in the unknown-benchmark cost-competitive model, with adversarial arrivals and guaranteed target attainment, over all initially operational graphs and all finite horizons. Then
\begin{equation}\label{eq:tight-capability}
 \boxed{\gamma^*(d,\Delta)=\begin{cases}
 1,&d=1,\\
 d\rho(\Delta),&d\geq2.
 \end{cases}}
\end{equation}

In particular, $\gamma^*(d,2^H)=d(1+H/2)$ for all integers $H\geq0$. The lower bound applies to randomized policies with almost-sure attainment against an oblivious adversary. Given $B$ and $d$, a hard augmentation bound with guaranteed attainment is
\begin{equation}\label{eq:rbg-aug}
 \beta\leq\max\{1,\min\{\Phi_k(\R_0)/B,\ d\Delta,\ c_\Delta L/B,\ c_\Delta d\}\}.
\end{equation}
\end{corollary}
\begin{proof}
Theorem~\ref{thm:specialist-opt} covers $d=1$. For $d\geq2$, combine Theorems~\ref{thm:hierarchical-lower} and~\ref{thm:rbg}. For the augmentation result, compute $\Phi_k(\R_0)$ and $L$ by the preceding polynomial-time procedures, choose either TRG or RBG according to the smaller of their respective upper bounds $\min\{\Phi_k(\R_0),d\Delta B\}$ and $\min\{c_\Delta L,c_\Delta d B\}$, and enforce a hard purchase cap equal to the floor of the chosen upper bound. On instances with $C^*\leq B$ the uncapped selected policy attains the target within this cap, and on every other instance the cap enforces the expenditure guarantee. This yields \eqref{eq:rbg-aug}. For integer budgets, a polynomial implementation can first reject all offers if $\Delta>T$ and replace $B$ by $\min\{B,T\}$ for computing the caps. We may take $d\leq n$. All caps are rational since $c_\Delta$ in~\eqref{eq:interpolation} has denominator dividing $2^{1+\lfloor\log_2\Delta\rfloor}$.
\end{proof}
For example, with $d=2$ and $\Delta=8$, the optimal cost ratio is five. In the reduced construction of Proposition~\ref{tasks} each of the two trees has eight primary tasks and twelve satellite tasks. The policy is forced to buy forty specialists on a sequence where eight two-task candidates suffice. The guarantee for a supplied budget is separate. The alternative sequences that force these purchases may have offline cost greater than eight.

For $d=2$ and $B=\Delta$, Theorem~\ref{thm:hierarchical-lower} and \eqref{eq:rbg-aug} also show that guaranteed worst-case budget augmentation is $\Theta(\log(\Delta+1))$ in this regime. For any fixed $\delta<1$, its probabilistic lower bound has the same order. 

\subsection{The role of the task count}\label{extensions}
\begin{proposition}[Fixed task count]\label{tasks}
On a feasible instance with $n$ tasks and $d\ge2$, RBG with $C=C_{\rm RBG}$ satisfies
\[
 \frac{C}{C^*}\le
 \min\left\{n,\ d\rho(\Delta),\ d\left(1+\tfrac12\log_2 n\right)\right\}.
\]
For $d\ge n$ the optimal worst-case ratio with $n$ tasks is exactly $n$. Let $H=\lfloor\log_2\Delta\rfloor$ and $h=2^H$. The optimal ratio is exactly $d\rho(\Delta)$ whenever
\[
 n\ge N(d,\Delta):=
 \begin{cases}
 d\Delta(1+H/2),&\Delta=h,\\
 d(\Delta+h(H+1)),&h<\Delta<2h.
 \end{cases}
\]
\end{proposition}
\begin{proof}
The potential $\sum_{B\in\mathcal B}|B|\ell_B$ starts at most $n\Delta$. Each hit replaces a block by disjoint subsets with labels at most $\ell_B-1$, decreasing the potential by at least $|B|$. Thus $C\le n\Delta$. A set attaining the initial minimum margin needs $\Delta$ new neighbors, so $C^*\ge\Delta$. Theorem~\ref{thm:rbg} gives the second bound.

For the third bound let $x_j$ count the specialists of task $j$ in the fixed completion. Set $\phi(z)=z\log_2 z$ with $\phi(0)=0$, and
\[
 G(B)=\tfrac12\left(\phi(w(B))-\sum_{j\in B}\phi(x_j)\right).
\]
For disjoint groups of masses $a\ge b$ the increase of $G$ upon merging is
$\tfrac12(\phi(a+b)-\phi(a)-\phi(b))\ge b$, by the entropy inequality in Lemma~\ref{interp}, with the zero case immediate. At each node merge the children in decreasing mass order, then append unused tasks individually. Thus $G$ of the parent minus the sum over children pays for every light child mass. This also gives $G\ge0$ by merging singletons. Summing through the forest and merging roots and leftover tasks bounds the total light mass by $G(\J)$. The latter is $L/2$ times the entropy in bits of $(x_j/L)_j$, hence at most $(L/2)\log_2 n$. Dropping caps in~\eqref{forest} and using $L\le dC^*$ proves the bound.

For tightness when $d\ge n$, start with one dedicated resource per task and $r_0$ universal resources. Offer $\Delta$ specialists per task followed by $\Delta$ universal offers. Replacing the final offers by empty ones forces every specialist by the singleton constraints, even for randomized policies with almost-sure success. The actual suffix alone attains the target, so the ratio is at least $n$. For $n=1$ the specialist policy also gives the claimed value.

For the large-$n$ claim, Section~\ref{subsec:hierarchical-lower} gives the second threshold directly. When $\Delta=h$, retain just one child tree in each copy. Its full-set margin is zero by~\eqref{neigh}, and all subset slacks and satellite forcing arguments apply within it. Align the $\Delta$ retained leaf positions across copies as before, using one shared offer per position. Each copy has $\Delta$ primaries and $H$ internal levels of $\Delta/2$ satellites each (none if $H=0$). Thus $d\Delta(1+H/2)$ purchases are forced against optimum $\Delta$. The shorter sequences can again be padded.

For either construction, add any desired number of isolated tasks with $k+1$ private initial resources each and no new offers. Each added component already tolerates $k$ failures. Disjointness therefore leaves initial resilience and all target decisions unchanged.
\end{proof}
The threshold is sufficient. For example, at $\Delta=1$ it reduces to $d$ and the exact ratio is $\min\{n,d\}$. Determining the least sufficient size in general remains open.

\paragraph{Allowing failure.}
In the model without a supplied budget, if success is required with probability at least $1-\delta$ on each feasible sequence, $0\le\delta<1$, the unrestricted ratio under \emph{unconditional} expected cost becomes $(1-\delta)\gamma^*(d,\Delta)$. Run the guaranteed policy with probability $1-\delta$ and otherwise buy nothing. Conversely, each forced purchase in Section~\ref{subsec:hierarchical-lower} has probability at least $1-\delta$ on its witness and hence on the common prefix. Sum these probabilities. For specialists each successful run costs at least $C^*$.

\subsection{Covering intersecting-supermodular demands}
Let $a$ be an integer function on nonempty subsets of $\J$, supermodular on intersecting pairs, with maximum $\Delta\ge1$. Each arriving unit-cost offer reveals a nonnegative integer-valued, monotone submodular function $g_i$ with $g_i(\varnothing)=0$ and
\[
 \sum_{j\in\J}g_i(\{j\})\le d.
\]
A purchase set $X$ succeeds if $\sum_{i\in X}g_i(Q)\ge a(Q)$ for every nonempty $Q$. The planner knows $a$. Use adversarial order, irrevocable purchases, no supplied budget and almost-sure attainment whenever feasible, as in Section~\ref{subsec:cost}. For example, $g_i(Q)=\min\{b_i,|S_i\cap Q|\}$ with integer $b_i\ge1$ allows one offer to supply several units to a group when $|S_i|\le d$.

\begin{theorem}[Online covering with intersecting-supermodular demands]\label{general}
The optimal worst-case ratio for this covering problem is
$\gamma^*(d,\Delta)$ of Corollary~\ref{cor:tight-capability}.
For $d=1$, the planner is given the advance promise that
the total singleton value of every offer is at most one.
For $d\geq 2$, the upper bound does not require advance
knowledge of $d$.
The upper bounds are attainable in polynomial time given
value oracles for the functions and polynomial bounds
on their value bit lengths.
\end{theorem}
\begin{proof}
Assignment is the special case $a(Q)=k-h_{\R_0}(Q)$ and $g_i(Q)=\mathbf1\{S_i\cap Q\ne\varnothing\}$. Thus the lower bounds apply. For the upper bound, the unclipped residual $a_X=a-\sum_{i\in X}g_i$ remains intersecting supermodular. Decompose using $[a_X]_+$ on nonempty sets and zero on the empty set. Buy an offer if $g_i(B)>0$ for some active block $B$, refining every such block. Indeed, for $Q$ meeting a positive maximizing block $B$ in its domain,
\[
 a_X(Q\cap B)\ge a_X(Q),\qquad g_i(Q\cap B)\le g_i(Q).
\]
The first inequality follows as in Lemma~\ref{lem:permanent-domination}. The second preserves it under every further purchase. A rejected offer is zero on every subset of every active block. The induction of Theorem~\ref{thm:preserve} therefore preserves all feasible continuations.

For $d\ge2$ a hit reduces the block label by at least one, and every proper subset already has smaller integer deficit. A processed node now satisfies $\ell_v-\mu_v\ge1$, which only changes the equality in~\eqref{forest} to an upper bound on $|\mathcal P|$. Submodularity and normalization give
$g_i(Q)\le\sum_{j\in Q}g_i(\{j\})$.
Replacing each optimal purchase by $g_i(\{j\})$ hypothetical specialists at each $j$ thus costs at most $d$ per offer and preserves feasibility. The mass argument and Lemma~\ref{cap} apply unchanged. For $d=1$ the same inequality and monotonicity force every nonzero offer to be a specialist. Section~\ref{subsec:specialists} applies with $p=[a]_+$ on nonempty sets, since the uncrossing proof uses only intersecting supermodularity of $a$.

For computation, fix a task $j$ and minimize $-a_X$ over subsets of the current domain containing $j$. This is ordinary submodular minimization on the remaining elements, since every pair intersects at $j$. Trying each $j$ gives a maximizer. Repeatedly test deletions by reoptimizing on the reduced domain until no proper subset attains the same maximum. For the specialist LP~\eqref{eq:specialist-residual}, minimize $x(Q)+y(Q)-a(Q)$ in the same way for separation. Standard submodular minimization and separation algorithms~\cite{schrijver2003combinatorial} give the claimed complexity.
\end{proof}

\section{Discussion and open questions}\label{sec:discussion}
The two-job example separates two sources of difficulty. Under a hard spending limit, a useful combination of hires can be lost by rejecting a candidate with no immediate benefit. Under a guaranteed target, the need to remain prepared for different continuations can force purchases that prove redundant. Random order helps with the first difficulty. In the unit-cost model, the ratio between the adversarial and random-order guarantees is $b(T-b+1)/T$. It equals one at either endpoint of the budget range. Quantifying this benefit for unequal costs remains open.

\paragraph{The role of the initial pool.}
The worst-case bound $n\Delta$ on the number of purchases can be much larger than the representative deficit $\Phi_k(\R_0)$. Determining when this finer bound is tight for an individual pool would clarify which features of the initial assignment matter most. A related problem is to recognize supermodularity of the deficit envelope without enumerating task subsets. The disjoint-set certificate yields a quantitative lower bound. How closely can a policy approach it for a given initial graph?

\paragraph{Limits of the guarantees.}
The exact general budget multiplier remains open for $\Delta\leq B<2\Delta$ beyond the one-level case. How the optimal multiplier depends jointly on $B$ and $d$ remains unclear. Without a supplied budget, Proposition~\ref{tasks} leaves the intermediate range $d<n<N(d,\Delta)$ open in general. For strict budgets, the compact constructions in Appendix~\ref{sec:compact} leave a gap between the lower bounds for small task systems and the unrestricted ratios. For fixed purchase budget and capability bound, Proposition~\ref{prop:effective} eliminates dependence on the horizon and task count. A sharper dependence on $b$ and $d$ would clarify the cost of guessing successive resilience levels.

\paragraph{Operational scope.}
The model allows free reassignment after recruitment ends. A manager facing absences during recruitment would also need to maintain a feasible assignment at intermediate dates. Limits on the number of workers who can switch jobs would further couple the assignment before a failure to the assignment after it. Both changes would require additional information about operations beyond the final pool. The staffing examples illustrate the information model. They provide no empirical estimate of costs or response times in a particular workplace.

\subsection*{AI methodology}
OpenAI Codex (GPT-6) was used to assist with mathematical development, proof refinement, literature review, computational checks, and manuscript preparation. Its mathematical contributions included the sharp competitive-ratio analysis, lower-bound constructions, and extensions of the main results. Anthropic Claude provided critical feedback on manuscript drafts. All theoretical results are supported by analytical proofs; computational checks served only as supplementary validation. The author takes responsibility for the content and correctness of the manuscript.

\clearpage
\appendix
\section*{Appendices}
\section{Supporting proofs}\label{sec:proofs}
\subsection{Proof of Corollary~\ref{cor:orders}}\label{ec:cor:orders}
\begin{proof}
The identity follows from the binomial formulas; the growth rates follow from the binomial coefficient asymptotics. For fixed $b$ the leading factors are $1/(b-1)!$ and $1/b!$, respectively.
\end{proof}
\subsection{Proof of Proposition~\ref{prop:mincut}}\label{ec:prop:mincut}
\begin{proof}
Construct a flow network with source $s$, sink $t$, task vertices and resource vertices. Give each arc from $s$ to a task capacity one, each task-to-compatible-resource arc capacity $M>n+|A|$, and each resource-to-$t$ arc capacity one. For each task $j$, replace the capacity on $(s,j)$ by $M$, forcing $j$ onto the source side of any minimum cut (the cut containing all tasks and resources on the source side costs $|A|<M$). For a fixed source-side task subset $Q$ containing $j$, the optimal resource subset on that side is exactly $N_A(Q)$: all those neighbors are forced there, and any other resource only increases cut capacity. The minimum cut with that task subset costs $n-|Q|+|N_A(Q)|$. Thus the constrained minimum cut value $\lambda_j$ satisfies
\[
\lambda_j-n=\min_{Q\ni j}h_A(Q),\qquad
\res(A)=\min_{j\in\J}\lambda_j-n.
\]
For each $j$ attaining the global minimum, take the inclusion-minimal source side of a minimum cut, obtained as the set reachable from $s$ in a residual network of a maximum flow. Its task part $Q(j)$ is tight and contains $j$. If $Q^*$ is any inclusion-minimal nonempty tight set, choose $j\in Q^*$. The cut with source-side tasks $Q^*$ and resources $N_A(Q^*)$ is a minimum cut for this forced task. The inclusion-minimal source side is contained in every minimum-cut source side, so $Q(j)\subseteq Q^*$; minimality gives equality. Hence every minimal tight set appears among the returned sets. Removing duplicates and all strict supersets of another returned set leaves exactly $\mathcal Q_A$.
\end{proof}
\subsection{Proof of Theorem~\ref{thm:task-matroid}}\label{ec:thm:task-matroid}
\begin{proof}
Set $a=\min\{m,\rho_j(A)\}$. Consider the original tasks together with $a$ additional copies of $j$. For any subset of this expanded task set containing copies of $j$, replace those copies by $j$ if $j$ is not already present and retain the other original tasks, obtaining a set $Q$ containing $j$. Its neighborhood is unchanged, and the original expanded subset has size at most $|Q|+a$. By definition, $|N_A(Q)|\geq |Q|+\rho_j(A)\geq |Q|+a$. Subsets containing no copies satisfy Hall's condition by operational feasibility. Thus all $n+a$ tasks can be matched, proving the lower bound in \eqref{eq:rep-rank}.

For the reverse bound, take $Q$ attaining $\rho_j(A)$. The $|Q|+m$ tasks in $Q$ and the $m$ copies collectively have only $|Q|+\rho_j(A)$ compatible resources. When $m>\rho_j(A)$, at least $m-\rho_j(A)$ of the expanded tasks must be unmatched. The matching size is also at most $n+m$. These two bounds give \eqref{eq:rep-rank}.

Choose $m=|\R_0|+T$, which bounds $\rho_j(A)$ for every pool $\R_0\subseteq A\subseteq\R_0\cup U$. Matching rank in this fixed expanded graph is the rank of a transversal matroid $\mathcal M_j$ on $\R_0\cup U$. Contracting the entire initial pool (which need not be independent) gives a matroid on $U$ with rank
\[
 \rank_{\mathcal M_j/\R_0}(X)=\nu_j^{(m)}(\R_0\cup X)-\nu_j^{(m)}(\R_0)=g_j(X).
\]
This proves the second assertion.
\end{proof}
\subsection{Proof of Theorem~\ref{thm:submod-target}}\label{ec:thm:submod-target}
\begin{proof}
By Theorem~\ref{thm:task-matroid}, truncating the matroid of rank $g_j$ at $a_j$ gives rank function $\widehat g_j$ (if $a_j$ exceeds the full rank, no truncation is necessary). Nonnegative sums of such ranks are normalized monotone submodular functions. Since $\R_0$ is operational, $\rho_j(\R_0\cup X)\geq k$ holds exactly when $g_j(X)\geq a_j$. Each term of $F_k$ is at most $a_j$, so equality with their sum is equivalent to satisfying all $n$ task-wise requirements, which is equivalent to the target by \eqref{eq:task-res}.
\end{proof}
\subsection{Proof of Theorem~\ref{thm:representative}}\label{ec:thm:representative}
\begin{proof}
Every target-achieving pool satisfies every task-wise requirement. For the converse, let $R$ hit all initially deficient sets. An initially nondeficient set remains nondeficient by monotonicity. For each initially deficient $Q$, choose $j\in Q\cap R$. Then $h_{\R_0\cup X}(Q)\geq\rho_j(\R_0\cup X)\geq k$. All robust Hall constraints therefore hold. The equivalence with the aggregate progress function follows from the proof of Theorem~\ref{thm:submod-target}.

If $R$ is not representative, there exists an initially deficient $Q$ disjoint from $R$. For $R\ne\varnothing$, add $\Delta$ distinct resources having capability set exactly $R$. Every Hall margin of a set containing a task $j\in R$ increases by $\Delta$, so $\rho_j(\R_0\cup X)=\rho_j(\R_0)+\Delta\geq k$. But $Q$ gains no neighbor and remains deficient. If $R=\varnothing$, the initial pool itself violates the target while all representative requirements are vacuous. This proves necessity for the universal statement. For a restricted candidate class or a fixed short horizon, the hitting condition remains sufficient but need not be necessary.
\end{proof}
\subsection{Proof of Corollary~\ref{cor:phi}}\label{ec:cor:phi}
\begin{proof}
Every representative set must meet a minimum-margin set, all of whose tasks have $\rho_j(\R_0)=r_0$ and hence $a_j=\Delta$. The lower bound follows; the upper bounds follow by selecting all tasks and using $a_j\leq\Delta$. At one level the minimal deficient sets are disjoint by Theorem~\ref{thm:bottlenecks} and each of their tasks has unit deficit. Selecting one task per minimal set is necessary and sufficient, yielding the equality.
\end{proof}
\subsection{Proof of Theorem~\ref{thm:task-ground}}\label{ec:thm:task-ground}
\begin{proof}
The empty set is independent and heredity is immediate. Let $I_1,I_2\in\mathcal I_k$ with $|I_1|<|I_2|$. Suppose that no $j\in I_2\setminus I_1$ can be added to $I_1$. For each such $j$, the singleton $\{j\}$ satisfies the required inequality because $I_2$ is independent. Therefore some nonempty $C\subseteq I_1$ satisfies $h_{\R_0}(C\cup\{j\})<k$. Since
\[
 h_{\R_0}(C\cup\{j\})=h_{\R_0}(C)+|N_{\R_0}(\{j\})\setminus N_{\R_0}(C)|-1,
\]
and $h_{\R_0}(C)\geq k$, integrality implies $h_{\R_0}(C)=k$ and $N_{\R_0}(\{j\})\subseteq N_{\R_0}(C)$.

Let $C_1,\ldots,C_m$ be the inclusion-maximal nonempty subsets of $I_1$ with margin exactly $k$. Two intersecting tight subsets of $I_1$ have a tight union by submodularity of $h_{\R_0}$ and independence of $I_1$, so these maximal subsets are disjoint. Associate each $j\in I_2\setminus I_1$ with one block $C_\ell$ containing a witnessing $C$, and each task of $I_1\cap I_2$ lying in a block with its own block. For the tasks $W_\ell\subseteq I_2$ assigned to a block, $N_{\R_0}(W_\ell)\subseteq N_{\R_0}(C_\ell)$. If $W_\ell\ne\varnothing$, independence of $I_2$ implies
\[
 |W_\ell|+k\leq |N_{\R_0}(W_\ell)|\leq |N_{\R_0}(C_\ell)|=|C_\ell|+k.
\]
Thus $|W_\ell|\leq |C_\ell|$, also when $W_\ell$ is empty. Any unassigned task of $I_2$ lies in $I_1\setminus\bigcup_\ell C_\ell$. Hence $|I_2|\leq\sum_\ell |C_\ell|+|I_1\setminus\bigcup_\ell C_\ell|=|I_1|$, a contradiction. This proves exchange.
\end{proof}
\subsection{Proof of Corollary~\ref{cor:optimal-reps}}\label{ec:cor:optimal-reps}
\begin{proof}
By Definition~\ref{def:representative}, $R$ is representative exactly when $\J\setminus R\in\mathcal I_k$. Taking complements in the weighted objective gives \eqref{eq:phi-greedy}. The maximum-weight independent set in the matroid of Theorem~\ref{thm:task-ground} is obtained by sorting tasks in nonincreasing order of $a_j$ and inserting a task whenever independence is preserved. The weights are nonnegative; ties can be broken arbitrarily. Each independence test is a restricted forced-cut computation as in Proposition~\ref{prop:mincut}. The $a_j$ are themselves computed by forced cuts. Thus at most $n$ independence tests after sorting suffice, each polynomial in the input size. Return the complement of the resulting independent set.
\end{proof}
\subsection{Proof of Proposition~\ref{prop:rep-offline}}\label{ec:prop:rep-offline}
\begin{proof}
Feasibility implies $\widehat g_j(U)=a_j$ for all $j\in R$. By Theorem~\ref{thm:representative}, $X$ achieves the target exactly when it spans each capped matroid. If $R$ has one task, a minimum-cost basis is obtained by the weighted matroid greedy algorithm, since positive costs make unnecessary elements undesirable. For two tasks, a set spans both matroids if and only if its complement is independent in both dual matroids. Thus minimizing $\sum_{i\in X}c_i$ is equivalent to maximizing $\sum_{i\in U\setminus X}c_i$ over common independent sets of the two dual matroids, solvable by weighted matroid intersection \cite{schrijver2003combinatorial}. The dual independence oracle uses the primal rank of the complement, evaluated by \eqref{eq:capped-match}. Feasibility itself can first be checked on $U$ by Proposition~\ref{prop:mincut}.
\end{proof}

\subsection{Proof of Theorem~\ref{thm:bottleneck-aug}}\label{ec:thm:bottleneck-aug}
\begin{proof}
Compute the $q$ initial minimal bottlenecks and keep them fixed. Buy a candidate if its effective capability set covers a previously uncovered bottleneck. Each acquisition newly covers at least one bottleneck, giving at most $q$ purchases. If the target is achievable from the full pool, every bottleneck has at least one supporting offer, and by the end of its first supporting arrival it is covered. Theorem~\ref{thm:bottlenecks} then proves success. Since the bottlenecks are disjoint, a candidate with at most $d$ skills hits at most $d$ of them. Thus every feasible optimum costs at least $\lceil q/d\rceil$; the ratio is at most $q/\lceil q/d\rceil\leq d$. The $B=1$ case follows directly from the single-candidate part of Theorem~\ref{thm:bottlenecks}.
\end{proof}
\subsection{Proof of Corollary~\ref{cor:q-exact}}\label{ec:cor:q-exact}
\begin{proof}
Fix any initial pool with $q$ minimal bottlenecks. Choose one task in each, calling one of these tasks the guard $g$ and numbering the others $1,\ldots,q-1$. Restrict every offer to these chosen tasks. The bottlenecks are disjoint, so Theorem~\ref{thm:bottlenecks} makes target attainment equivalent to covering these $q$ tasks. Offer specialists for all $q-1$ numbered tasks, then one final candidate supporting $g$ and every numbered task except an unknown $j$. An optimum of size two consists of specialist $j$ and the final candidate. Each successful policy must buy both. For any fixed realization of prefix purchases, at most $\min\{q-1,\max\{0,K-1\}\}$ values of $j$ permit success; a full prefix budget cannot buy the final candidate. Averaging over a uniform $j$ gives the necessary condition \eqref{eq:prob-aug}. At $\delta=0$, $K\geq q$. The matching upper bound and boundary cases follow from Theorem~\ref{thm:bottleneck-aug}.
\end{proof}
\subsection{Proof of Theorem~\ref{thm:layers}}\label{ec:thm:layers}
\begin{proof}
Maintain $k+1$ pairwise disjoint independent sets $I_0,\ldots,I_k$. Process every initial resource into the first layer where it can be inserted without violating independence; if none exists, leave it unassigned to a layer but retain it in the pool because its acquisition cost is sunk. The first layer is a maximal independent subset of the initial pool and therefore has size $n$. On each new arrival, acquire it and insert it into the first layer preserving independence if any exists; otherwise reject it. Layers only grow and no resource is stored in two layers. Each has size at most $n$, and the first is already full, so at most $kn$ additional acquisitions occur.

Write $U_t$ for the initial and all encountered candidate resources and $A_t$ for the initial and acquired resources. Fix $F\subseteq U_t$ with $|F|\leq k$. At least one of the $k+1$ disjoint layers is untouched by $F$. Every rejected resource was dependent on that layer at its arrival, and hence lies in the closure of its current (larger) independent set. It is therefore in the closure of $A_t\setminus F$. Every surviving rejected resource is spanned by the surviving acquired pool, giving
\begin{equation}\label{eq:rank-preserver}
\rank_{\mathcal M}(A_t\setminus F)=\rank_{\mathcal M}(U_t\setminus F),
\qquad |F|\leq k.
\end{equation}
If $U_T$ is $k$-resilient, the right-hand side equals $n$ for every allowed failure, so the policy succeeds. The budget bound follows. One may stop acquisitions as soon as the target is attained to save cost; the stronger rank-preservation statement refers to the untruncated algorithm.
\end{proof}
\subsection{Proof of Theorem~\ref{thm:flexible}}\label{ec:thm:flexible}
\begin{proof}
The robust Hall inequalities reduce to $|N_X(Q)|\geq |Q|-(n-\Delta)$ for every nonempty $Q$. Since $\Delta\leq n$, the empty set also satisfies this inequality. The matching deficiency formula $\nu(X)=n-\max_{Q\subseteq\J}(|Q|-|N_X(Q)|)$ gives \eqref{eq:flexible-rank}. The function $\nu$ is a transversal matroid rank. Acquire a candidate if its addition increases $\nu(X)$, stopping at rank $\Delta$. The acquired set stays independent, so each accepted candidate increases rank by one. Any rejected candidate before reaching the target lies in the closure of the acquired set at its arrival and hence remains spanned. Thus the target is attained whenever $\nu(U)\geq\Delta$. By Lemma~\ref{lem:unit}, at least $\Delta$ purchases are necessary for any initial pool with resilience $r_0$. The online cost is therefore optimal.
\end{proof}
\subsection{Proof of Lemma~\ref{lem:supermod-rank}}\label{ec:lem:supermod-rank}
\begin{proof}
The function is normalized (use $Q=\J$ at $X=\varnothing$), nonnegative, integer-valued and monotone. The choice $Q=\J$ gives $r_u(X)\leq |X|$, while $Q=\varnothing$ gives $r_u(X)\leq U_0$. To prove submodularity, let $P,Q$ be minimizing task subsets for $X,Y$, respectively. Counting each candidate's contribution gives
\begin{align*}
 |N_X(P)|+|N_Y(Q)|\geq{}& |N_{X\cup Y}(P\cap Q)|\\
 &+|N_{X\cap Y}(P\cup Q)|.
\end{align*}
Indeed, a candidate in just one of $X,Y$ contributes on the right only if it intersects $P\cap Q$; one in both contributes the two neighborhood indicators, which satisfy the inequality by the coverage property. Supermodularity of $u$ now implies
\[
 r_u(X)+r_u(Y)\geq r_u(X\cup Y)+r_u(X\cap Y),
\]
using $P\cap Q$ and $P\cup Q$ as admissible choices on the right. The standard matroid rank axioms are satisfied \cite{schrijver2003combinatorial}. Finally, the minimum equals $U_0$ exactly when every term is at least $U_0$.
\end{proof}
\subsection{Proof of Proposition~\ref{prop:disjoint-envelope}}\label{ec:prop:disjoint-envelope}
\begin{proof}
Necessity follows by normalization. For sufficiency, take arbitrary $P,Q$ and maximizers $P'\subseteq P$, $Q'\subseteq Q$ in the definition of $\bar p$. If either maximum is zero, monotonicity proves the desired supermodular inequality. Otherwise both maximizers are nonempty and have positive uncapped deficits. If they are disjoint, apply the assumed superadditivity to $P',Q'$ and monotonicity. If they intersect, the uncapped function $a(Z)=k-h_{\R_0}(Z)$ is supermodular on intersecting nonempty sets, by submodularity of $h_{\R_0}$. Hence
\[
 \bar p(P)+\bar p(Q)=a(P')+a(Q')\leq a(P'\cup Q')+a(P'\cap Q')
 \leq\bar p(P\cup Q)+\bar p(P\cap Q).
\]
This completes the proof.
\end{proof}
\subsection{Proof of Corollary~\ref{cor:single-online}}\label{ec:cor:single-online}
\begin{proof}
By Theorem~\ref{thm:universal-matroid}, the policy is exactly the greedy independence algorithm for the rank function $f$. A maximal independent subset of any prefix spans that prefix, and rejected candidates remain in its closure. The attained rank equals the number of purchases. Thus the cost is $\Delta$ if the target is feasible, matching the universal lower bound in Lemma~\ref{lem:unit}. Resilience comparisons can be performed in polynomial time by Proposition~\ref{prop:mincut}.
\end{proof}
\subsection{Proof of Theorem~\ref{thm:bounded-capability}}\label{ec:thm:bounded-capability}
\begin{proof}
Let $X^*$ be an offline minimum-cardinality target-achieving set, with $C^*=|X^*|$, and define $R^*=\bigcup_{i\in X^*}S_i$. Every initially deficient task set has at least one neighbor in $X^*$ by the target Hall inequalities. Therefore $R^*$ is representative. Since $|R^*|\leq dC^*$ and $a_j\leq\Delta$,
\[
 \Phi_k(\R_0)\leq\sum_{j\in R^*}a_j\leq\Delta|R^*|\leq d\Delta C^*.
\]
The bound on the online cost follows from Theorem~\ref{thm:trg}, and polynomial-time implementation follows from Corollary~\ref{cor:optimal-reps} and the forced-cut marginal tests. For the known-budget guarantee, run TRG with a hard purchase cap $K=\lfloor\min\{\Phi_k(\R_0),d\Delta B\}\rfloor$. When $C^*\leq B$, the uncapped run attains the target with no more than $K$ purchases, so the cap does not prevent attainment. On other instances the cap ensures the stated hard expenditure limit. Prefix preservation is claimed for uncapped TRG, not for arbitrary executions stopped by this extra budget cap.
\end{proof}
\subsection{Proof of Theorem~\ref{thm:d-lower}}\label{ec:thm:d-lower}
\begin{proof}
Use $n=d$ tasks and $r_0+1$ dedicated initial resources per task. Present $\Delta$ specialist candidates for every task in a common prefix of length $d\Delta$. The horizon is $T=(d+1)\Delta$. In one continuation the remaining $\Delta$ offers have empty capability sets; in the other they are universal (and hence have capability size $d$). In the first continuation every selection attaining the target contains all prefix specialists, so every policy that guarantees success must buy them all. It makes the same prefix purchases in the second continuation, whose offline optimum is $\Delta$ universal candidates. Its cost is at least $d\Delta$, hence the ratio is at least $d$. For a randomized policy that succeeds almost surely, the required purchases occur with probability one in the first continuation and hence also in the common prefix of the second, giving the expected-cost lower bound for a fixed instance. When a larger dimension is required, this construction can be embedded in a system with additional tasks by supplying those tasks with sufficiently resilient dedicated initial resources; the stated worst case already follows with $n=d$.
\end{proof}
\subsection{Proof of Lemma~\ref{lem:partition}}\label{ec:lem:partition}
\begin{proof}
Only supermodularity needs proof. Let $a(P)=k-h_{\R_0}(P)$ for nonempty $P$. Then $a$ is intersecting supermodular; maximizing the sum of $a$ over subpartitions is equivalent to \eqref{eq:partition-deficit} because negative terms can be omitted. Choose optimal subpartitions of two sets $P,Q$ with nonnegative uncapped weights and combine them as a multiset. Each task occurs at most twice, and tasks occurring twice belong to $P\cap Q$. If two sets intersect but neither contains the other, replace them by their union and intersection. Intersecting supermodularity preserves or increases their total uncapped weight. The operation preserves the multiplicity of every task and strictly increases the sum of squared set sizes, which is bounded since the multiset size and task universe are finite. Thus uncrossing terminates in a laminar multiset.

Choose one copy of each inclusion-maximal set for an outer disjoint collection. Every remaining set lies within an outer set, and the remaining sets are disjoint because no task can occur more than twice. Each remaining set is contained in $P\cap Q$ because its tasks have multiplicity two. The outer sets are contained in $P\cup Q$. The sum of uncapped weights of these two collections is at least the original sum. Dropping negative terms if any gives admissible subpartitions for the two sets. Hence $p^\oplus(P)+p^\oplus(Q)\leq p^\oplus(P\cup Q)+p^\oplus(P\cap Q)$. This proves supermodularity.
\end{proof}
\subsection{Proof of Theorem~\ref{thm:specialist-opt}}\label{ec:thm:specialist-opt}
\begin{proof}
Apply Lemma~\ref{lem:supermod-rank} to $u=p^\oplus$, using $|N_X(Q)|=x_X(Q)$, to obtain \eqref{eq:specialist-rank}. Equation~\eqref{eq:partition-target} gives the equivalence with target attainment. A feasible ground set has rank $L$, hence every feasible set contains a basis of $L$ elements and no smaller set attains the target. Greedily purchase each rank-increasing specialist until rank $L$ is attained. The selected set is independent and spans every observed prefix, so it attains rank $L$ whenever the complete ground set does. On an infeasible instance the number of purchases is its terminal rank, at most $L$. The polynomial implementation is in Section~\ref{subsec:specialists}.
\end{proof}
\section{Hardness with Compact Task Systems}\label{sec:compact}
The exact adversarial construction uses $n=T$ tasks, whereas the finite-field construction in Theorem~\ref{thm:ro} may have up to $\binom pb$ tasks for a large prime $p$. The following constructions from the fixed-budget analysis give complementary dimension-sensitive statements: exponential hardness with a linear number of tasks when the budget grows, and polynomial-in-horizon hardness with only logarithmically many tasks for each fixed budget.
\begin{proposition}[Linear-size random-order hardness]\label{prop:linear-random}
For every integer $m\geq 1$ and every feasible randomized policy $\pi$, there exists a fixed unit-cost candidate multiset with a dedicated initial pool, $n=T=3m$, and $B=2m$ such that $V^*(\mathcal{I},B)=1$ and $\mathbb E[V_\pi(\mathcal{I},B)]\leq (5/6)^m$ under uniformly random arrivals.
\end{proposition}

\begin{proof}
Construct $m$ disjoint groups of three tasks, with one dedicated initial resource per task. In group $\ell$, denote the numbered tasks by $u_{\ell,1}$ and $u_{\ell,2}$ and the guard by $g_\ell$. The three candidates $a_{\ell,1},a_{\ell,2},b_\ell$ have capabilities
\[
 S_{a_{\ell,1}}=\{u_{\ell,2}\},\qquad
 S_{a_{\ell,2}}=\{u_{\ell,1}\},\qquad
 S_{b_\ell}=\{g_\ell,u_{\ell,j_\ell}\}.
\]
Thus $a_{\ell,1}$ serves only task 2 and $a_{\ell,2}$ serves only task 1. Draw the indices $j_\ell$ independently and uniformly from $\{1,2\}$. The identity of $b_\ell$ is fixed. Only its capabilities depend on $j_\ell$. Independently permute all $3m$ identities uniformly at random.

Only $b_\ell$ covers the guard. The numbered task it misses requires $a_{\ell,j_\ell}$, which explains the reversed indexing. Thus each group needs at least two purchases, and its unique two-offer cover is $\{a_{\ell,j_\ell},b_\ell\}$. The budget $2m$ allows exactly these pairs for a successful selection. Buying them gives the offline optimum of one because each guard has just one new neighbor.

Condition on the permutation of candidate identities, and let $Z$ be the number of copies in which the $b$-offer arrives after both $a$-offers. Consider those copies in the order of their $b$-offer arrivals. At each such arrival, the policy's decisions on both $a$-offers in that copy are already fixed. Given the preceding history, the current index $j_\ell$ is still an independent uniform draw. Thus the conditional probability that the policy has bought exactly the required $a$-offer is at most $1/2$. Iterating through these reveals, the conditional probability of attaining resilience one is at most $2^{-Z}$.

The relative orders within the disjoint triples are independent and uniform, as can be seen by generating the permutation from independent continuous priorities for the candidates. Thus $Z$ has a binomial distribution with parameters $m$ and $1/3$, and averaging yields
\begin{equation}
    \mathbb E[V_\pi(\mathcal{I},B)]
    \leq \mathbb E[2^{-Z}]
    = \left(\frac23+\frac{1}{3}\cdot\frac12\right)^m
    = \left(\frac56\right)^m.
\end{equation}
This expectation averages over the indices $j_1,\ldots,j_m$, the permutation, and the policy's random bits. Some fixed index vector therefore attains the stated upper bound with expectation over the permutation and the policy's random bits.
\end{proof}

\begin{theorem}[Compact fixed-budget hardness]\label{thm:compact}
For integers $T\geq b\geq2$, with $m=\lfloor T/b\rfloor$, the worst-case competitive ratio is at least $\max\{1,m^{b-1}/2\}$ in either arrival model, already for $b+2^{b-1}\lceil\log_2(2T^b)\rceil$ tasks and a dedicated initial pool. For fixed $b$, this is $\Omega_b(T^{b-1})$ on $O_b(\log T)$ tasks as $T$ grows.
\end{theorem}
\begin{proof}
For the lower bound, partition the $T$ candidate identities into $b$ types with sizes differing by at most one, and let $m=\lfloor T/b\rfloor$. Each identity has a binary label of length $\ell=\lceil\log_2(2T^b)\rceil$. Use one task for each type that can be covered only by candidates of that type. Also, for each bit position $h$ and each vector $z\in\{0,1\}^b$ of odd parity, create a task $(h,z)$. A candidate of type $i$ covers $(h,z)$ exactly when bit $h$ of its label differs from $z_i$. Give every task exactly one dedicated initial resource. The number of tasks is $b+\ell 2^{b-1}$.

A purchase covering all type tasks within budget must select exactly one candidate per type. For such a tuple, a task $(h,z)$ is uncovered precisely when its selected labels have bit vector $z$ at position $h$. Hence the tuple covers all tasks if and only if the bitwise exclusive-or of its labels is zero. By the dedicated-pool coverage equivalence in Lemma~\ref{lem:dedicated}, this condition characterizes resilience one. A covering tuple has exactly one acquired resource supporting each type task, so it cannot achieve resilience two.

Independently and uniformly choose one identity per type to form a hidden tuple. Draw its labels uniformly subject to their exclusive-or being zero. Draw the other labels independently and uniformly, and independently choose a uniform arrival permutation. The hidden tuple always attains value one. For any other tuple with one identity per type, at least one label comes from outside the hidden tuple and is independent and uniform conditional on all other labels of that tuple. Thus the probability that this other tuple also has exclusive-or zero is $2^{-\ell}$. There are at most $T^b$ tuples, so the event $E$ that the hidden tuple is the unique covering tuple has probability at least $1-T^b2^{-\ell}\geq 1/2$. This event depends only on the candidate instance, so conditioning on it preserves uniform arrivals for each fixed candidate multiset.

To bound the probability of buying the hidden tuple, use a reference sequence with independent uniform labels for all identities. Draw the hidden identities and arrival permutation independently of these labels. In the planted sequence, replace only the label of the last hidden identity to arrive by the exclusive-or of the other hidden labels. For each fixed tuple and permutation, the resulting labels have the planted distribution above. The offers before the last hidden arrival are identical in both sequences. Coupling the policy's private random bits as well, a policy that buys the hidden tuple must have made its first $b-1$ purchases from the hidden tuple on the reference sequence: any extraneous purchase makes acquiring all $b$ hidden identities impossible.

Conditional on the reference sequence and the policy's random bits, its first $b-1$ purchases, if they exist, are fixed and independent of the hidden tuple. If these have distinct types, their probability of belonging to the tuple is at most $m^{-(b-1)}$; if not, it is zero. If the policy makes fewer than $b-1$ purchases, success is impossible. Hence the probability of buying the hidden tuple is at most $m^{-(b-1)}$. On $E$, earning positive reward requires buying that tuple. Therefore
\[
    \mathbb E[V_\pi(\mathcal I,B)\mid E]
    \leq \frac{\Pr(\text{policy buys the hidden tuple})}{\Pr(E)}
    \leq \frac{2}{m^{b-1}} .
\]
Averaging over instances conditional on $E$ yields a fixed multiset with offline reward one and expected online reward at most $2/m^{b-1}$ under uniform arrivals. For adversarial order, averaging further yields a fixed permutation of that multiset with the same bound over private randomization. Since the offline reward is one, this proves the stated lower bound.
\end{proof}

\section{A worked example of the random-order construction}\label{app:ro-example}
The lower bound in Theorem~\ref{thm:ro} uses a task system in which a successful purchase can depend on the sum of the candidates' labels. To see how the tasks enforce this condition, take a budget of $b=2$ and work in $\mathbb F_5=\{0,1,2,3,4\}$.

\paragraph{Constructing the tasks.}
Of the ten unordered pairs of distinct labels, only $\{1,4\}$ and $\{2,3\}$ sum to zero modulo five. Omit these two pairs and create one task $J_L$ for each of the remaining eight pairs $L$. Give each task one dedicated initial resource. By Lemma~\ref{lem:dedicated}, increasing resilience from zero to one requires the acquired candidates to cover all eight tasks.

A candidate with label $z$ can perform $J_L$ exactly when $z\notin L$. Thus the pair indexing a task lists the two labels \emph{excluded} from that task. For example, neither label $1$ nor label $2$ can cover $J_{\{1,2\}}$, whereas label $4$ can. The table lists all tasks missed by a candidate of each label, writing $J_{ij}$ for $J_{\{i,j\}}$.
\begin{center}
\begin{tabular}{@{}cl@{}}
\toprule
Label & Tasks the candidate cannot perform\\
\midrule
$0$ & $J_{01}, J_{02}, J_{03}, J_{04}$\\
$1$ & $J_{01}, J_{12}, J_{13}$\\
$2$ & $J_{02}, J_{12}, J_{24}$\\
$3$ & $J_{03}, J_{13}, J_{34}$\\
$4$ & $J_{04}, J_{24}, J_{34}$\\
\bottomrule
\end{tabular}
\end{center}

\paragraph{Testing a purchase.}
Two candidates cover all tasks exactly when their rows have no missed task in common. Labels $1$ and $2$ both miss $J_{12}$, so buying them leaves resilience at zero. Labels $1$ and $4$ have disjoint lists. The only task they could both miss would be $J_{14}$, which was omitted because $1+4\equiv0\pmod5$. Buying them raises resilience to one. It cannot rise further because, for example, only one of the two candidates can perform $J_{01}$.

\paragraph{Connection to random arrivals.}
Suppose the four offers have distinct labels $0,1,2,4$. The only successful pair is $\{1,4\}$. The policy in the upper bound buys the first arrival and then the first candidate that increases resilience. It succeeds exactly when the first label is $1$ or $4$, an event of probability $2/4$ under uniform random order. Its expected gain is therefore $1/2$, compared with an offline gain of one. This example illustrates the policy and the task construction. The lower bound for \emph{all} policies uses the distribution over hidden sets and labels in Theorem~\ref{thm:ro}.

\section{Binary digit sums}\label{digits}
For completeness we prove~\eqref{graham} by induction on $a+b$ for $a\ge b\ge0$. Pairing consecutive even and odd integers gives
\[
 \Sigma_2(2q)=2\Sigma_2(q)+q,\qquad \Sigma_2(2q+1)=\Sigma_2(q)+\Sigma_2(q+1)+q.
\]
Equivalently $\Sigma_2(n)=\Sigma_2(\lfloor n/2\rfloor)+\Sigma_2(\lceil n/2\rceil)+\lfloor n/2\rfloor$, which proves equality for a balanced split. The case $b=0$ is immediate. Otherwise pair the lower half of $a$ with the upper half of $b$, and the upper half of $a$ with the lower half of $b$. Their two sums are the rounded halves of $a+b$ in some order. Applying induction to each pair shows that $\Sigma_2(a+b)-\Sigma_2(a)-\Sigma_2(b)$ is at least
\[
 \min\{\lfloor a/2\rfloor,\lceil b/2\rceil\}
 +\min\{\lceil a/2\rceil,\lfloor b/2\rfloor\}
 +\lfloor(a+b)/2\rfloor-\lfloor a/2\rfloor-\lfloor b/2\rfloor.
\]
The two minima sum to $b$ unless $a=b$ is odd. In that case the sum is $b-1$ and the rounding term is one.
\end{document}